\documentclass[twocolumn]{aastex631}

\usepackage{appendix}
\usepackage{multirow}
\usepackage{tikz}

\usepackage{comment}
\begin{document}

\title{Astrosat UV Deep field VI: A search for XUV disk candidates at $0.45\lesssim z\lesssim0.65$}

\author[0009-0009-7497-3431]{Pushpak Pandey}
\affiliation{Inter-University Centre for Astronomy and Astrophysics, Ganeshkhind, Post Bag 4, Pune 411007, India}
\email{pushpak@iucaa.in}

\author[0000-0002-8768-9298]{Kanak Saha}
\affiliation{Inter-University Centre for Astronomy and Astrophysics, Ganeshkhind, Post Bag 4, Pune 411007, India}

\author[0000-0001-6350-7421]{Shyam N. Tandon}
\affiliation{Inter-University Centre for Astronomy and Astrophysics, Ganeshkhind, Post Bag 4, Pune 411007, India}

\begin{abstract}
Extended ultraviolet (XUV) emission is a key tracer of ongoing disk growth, yet direct detections beyond the local Universe remain scarce due to observational limitations and the lack of deep, high-resolution UV imaging. We present the first systematic search for XUV-disk candidates at intermediate redshifts. Using \textit{AstroSat}/UVIT N242W-band imaging, probing rest-frame $\sim1400$–$1600,\text{\AA}$, from the JADES-DR2 and AUDF GOODS-South fields, we identify ten candidate XUV-disk galaxies in the redshift range $z = 0.45$-$0.65$. We employ a forward-modeling approach to infer their intrinsic UV surface brightness profiles, enabling robust measurements of disk scale lengths while accounting for the effects of the UVIT point-spread function, and identify potential UV clumps in their outer regions. While comparisons with PSF-matched HST and JWST observations do not reveal unambiguous UV excess in all cases, the derived structural properties and extended UV emission suggest that these systems are viable XUV-disk candidates at intermediate redshift. These results provide an initial step toward building statistically meaningful samples of XUV disks beyond the local Universe and highlight the importance of future deep UV surveys for understanding disk growth across cosmic time. 
\end{abstract}

\section{Introduction} \label{sec:intro}
Extended ultraviolet (XUV) emission in disk galaxies provides direct evidence for ongoing, low-efficiency star formation in their outer regions. Such emission, originally discovered by GALEX in nearby galaxies (\citealt{Thilker_2005ApJ...619L..79T, Thilker_2007ApJS..173..538T, Gil_de_paz_2005,Lemoinas2011,2021ApJPadave,2025Bernaud}), often extends well beyond the traditional optical radius (R${25}$), sometimes reaching several times the exponential scalelength of the stellar disk.
These outer-disk star-forming regions typically exhibit low gas densities and long dynamical timescales, yet they continue to form stars at surface densities as low as $\Sigma_\mathrm{SFR} \approx 10^{-4}$ M$_\odot$ yr$^{-1}$ kpc$^{-2}$ (\citealt{Bigiel2010,Bouquin2018}).
The presence of such star formation supports the inside-out growth scenario of galactic disks (\citealt{MunozMateos2007,Wang2011}), wherein galaxies gradually build their stellar mass by extending their star-forming regions over cosmic time, through many scenarios, for example- Minor mergers, gas accretion etc. \citep{2015Lopez_sanchez, 2021Byun}.

While XUV disks are well documented in the local Universe,  their occurrence and properties at intermediate redshifts (z $\gtrsim$ 0.25) remain poorly constrained.
Observationally. The challenge arises from cosmological surface-brightness dimming \citep{Tolman1930} and the limited spatial resolution of ultraviolet instruments.
Even for large disk galaxies, these effects can blend faint outer components with the inner light profile, making it difficult to isolate genuine extended UV emission.
Yet, constraining the incidence of XUV disks beyond the nearby Universe is essential for understanding when and how outer-disk star formation became inefficient and how gas accretion continued after the peak of cosmic star formation (\citealt{Madau2014, Whitaker2014}).

Indirect evidence for extended star formation at higher redshift has been inferred from optical rest-frame UV profiles (\citealt{Nelson2016,Shibuya2015,Szomoru2011}) and stacking analyses (\citealt{Patel2013}), suggesting that disks at z $\sim$ 0.5–1 often exhibit diffuse outskirts consistent with ongoing star formation.

A direct census of individual XUV galaxies at intermediate redshift is missing, largely because of the wide PSFs ($\approx4''-5''$) of available UV instruments such as GALEX, which smear out substructures and hinder conventional surface-brightness decomposition. 

Forward modelling approaches, wherein model light profiles are convolved with the instrument PSF before comparison with the data, offer a robust way to recover the intrinsic disk structure in such cases \citep{profiler2016, 2022NaturBorgohain}.
When combined with careful background estimation and completeness testing, they enable reliable recovery of low-surface-brightness components even in moderately resolved data. This makes them well-suited for identifying extended disks where direct profile extraction may be difficult.

In this work, we present a search for XUV candidate galaxies at $0.45 < z < 0.65$ based on forward-modelling of exponential disk profiles applied to ultraviolet imaging data. Our primary objective is to establish a catalog of XUV candidates at intermediate redshift and to assess the reliability of PSF-convolved disk modelling for identifying low-surface-brightness outskirts.

\section{Archival Data and observations} 
\label{sec:data}
We use archival multiwavelength observations from the GOODS–South field, combining data from the Hubble Space Telescope (HST) Advanced Camera for Surveys (ACS) and Wide Field Camera 3 (WFC3; \citealt{Illingworth2016,Whittaker_2019ApJS..244...16W}), and the James Webb Space Telescope (JWST) NIRCam instrument (\citealt{Jades_dr1,Einstein_2023b}), specifically the JADES DR2 survey available through the Mikulski Archive for Space Telescopes (MAST), DOI:10.17909/8tdj-8n28.
Ultraviolet imaging from the Ultraviolet Imaging Telescope on board AstroSat (UVIT; \citealt{kanak_saha_AUDFCat}) provides rest-frame UV coverage, enabling us to perform photometry across a wide wavelength range, $\lambda \sim 1200$–$44{,}000~\text{\AA}$.
Spectroscopic redshifts are taken from the VIMOS Public Extragalactic Redshift Survey (\citealt{Spectrum_VLT_2010A&A...512A..12B}) and the 3D-HST grism data release (\citealt{2016Momcheva_3dhst})

\section{Sample Selection}

\begin{figure*}[ht!]
    \centering
    \includegraphics[width=2.1\columnwidth]{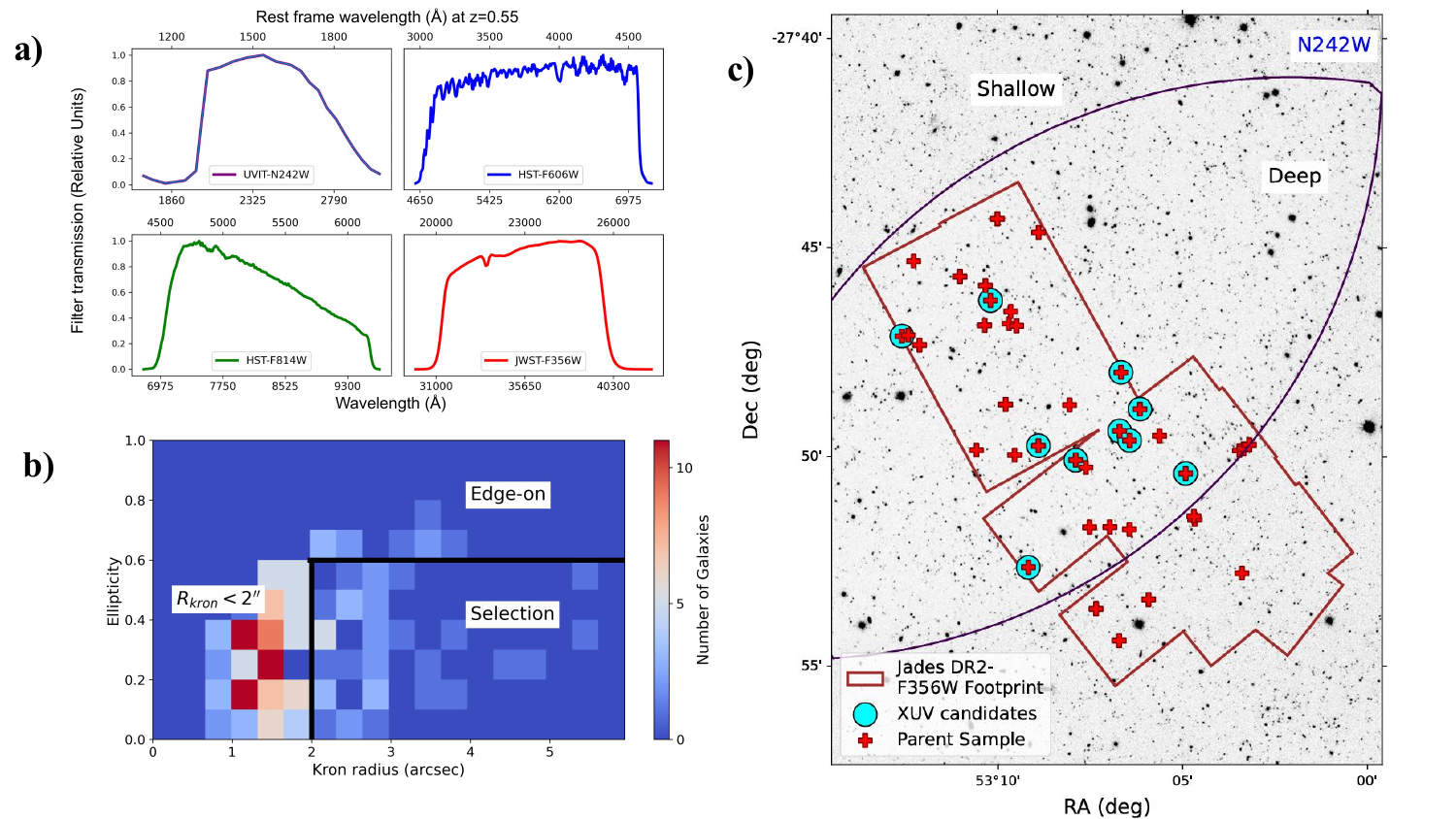}
    \caption{\textbf{(a)} UVIT/N242W, HST-ACS/F606W, HST-ACS/F814W and JWST-NIRCam/F356W filter responses are shown along with the restframe wavelengths covered by these filters at the targeted redshift $z=0.55$. \textbf{(b)} Two-dimensional distribution of galaxy ellipticity and size (Kron radius) from the HLF catalog \citep{Whittaker_2019ApJS..244...16W} in the redshift range of $z=0.45-0.65$ and within the JADES DR2-F356W footprint, illustrating the structural selection criteria. \textbf{(c)} Spatial distribution of galaxies with $0.45 < z < 0.65$ within the JADES DR2-F356W footprint, overlaid on the UVIT–AstroSat GOODS–South N242W image. Galaxies meeting the structural criteria in panel (b) are marked with red plus symbols and define the parent sample, while XUV candidates identified through forward modeling are highlighted with cyan circles.}
    \label{fig:XUV_Distribution_Field}
\end{figure*}

For the sample selection, we begin by cross-matching the HLF Goods south photometry catalog \citep{Whittaker_2019ApJS..244...16W} with two GOODS South spectroscopy catalogs made using datasets from VLT-VIMOS \citep{Spectrum_VLT_2010A&A...512A..12B} and HST-GRISM \citep{2016Momcheva_3dhst}. We select the objects HLF catalog having spectroscopic redshifts between 0.45 to 0.65. 
We select this redshift range such that the UVIT N242W band samples the rest-frame FUV emission near $\sim1500,\text{\AA}$ (Figure~\ref{fig:XUV_Distribution_Field}), which traces recent star formation on timescales of $\sim100$ Myr.
We only select the objects with spectrum quality `A' and `B' for the VIMOS catalog or `use grism=1' for the 3D-HST GRISM catalogue, to ensure the presence of at least 2 lines to confirm redshift.

We applied structural cuts based on HST imaging. Specifically, we excluded edge-on galaxies (Kron ellipticity $\text{Eps} < 0.6$), to ensure a better fit with conventional disk models. In addition, we removed compact systems with Kron semi-major axes $\leq 2''$, to ensure adequate spatial sampling of galaxy outskirts in the UVIT-N242W observations ( for reference, the UVIT-N242W PSF FWHM is $1.2''$). After these cuts, the working sample contained 136 galaxies.

We then cross-matched this subsample against the JWST JADES DR2 catalog \citep{Einstein_2023b} to identify galaxies lying within the footprint of the F356W imaging. This step yielded 39 objects, which we define as our parent sample. These galaxies were subsequently matched with the UVIT N242W catalog \citep{kanak_saha_AUDFCat}, to check for N242W detection necessary to probe extended UV (XUV) features. The UV images were analysed using forward disk modelling (presented in section \ref{sec:forward_modelling}) to characterise low surface-brightness features and detect XUV emission.

\begin{figure}[h]
    \centering
    \includegraphics[width=1\columnwidth]{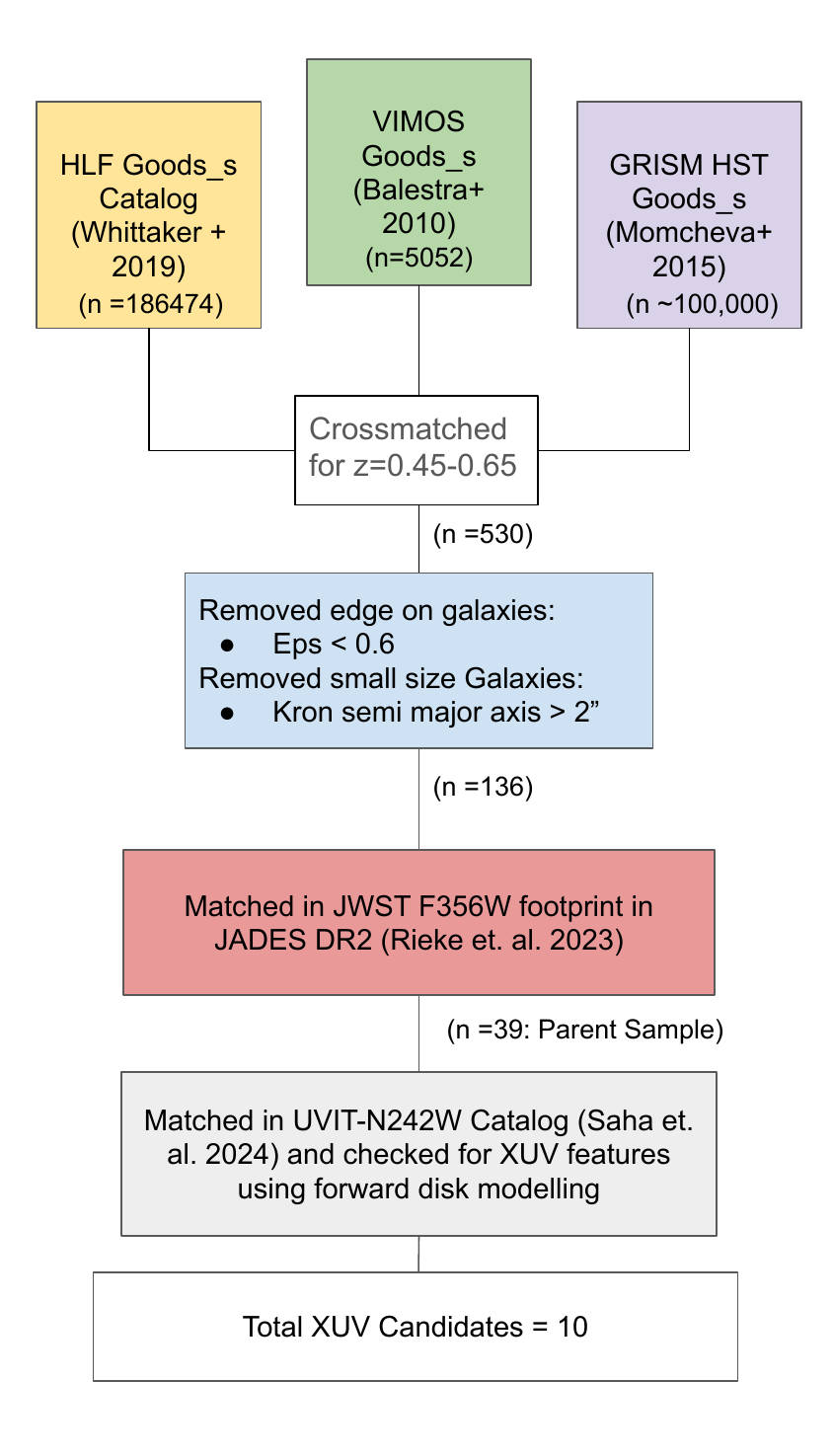}
    \caption{Flow chart showing the sample selection process.}
    \label{fig:Selection_criteria}
\end{figure}

From this analysis, we identified a total of 10 galaxies exhibiting XUV features. Based on their radial UV light profiles, 
three satisfy the criteria for Type II XUV disks, three satisfy the Type I criteria, and one exhibits both Type I and Type II characteristics (Mixed type), following the definitions of \citet{Thilker_2007ApJS..173..538T}. The remaining three galaxies are classified as UV-bright systems that lie close but marginally fail the T07 XUV Type-II criteria. This final set forms the working sample of XUV galaxy candidates used in this study. A simplified flowchart with all the steps in our sample selection is presented in Figure \ref{fig:Selection_criteria}. Also the distribution of these sources across the Goods South field is shown in Figure \ref{fig:XUV_Distribution_Field}.

\section{Radial disk profiles and Forward modeling of UV disks}
\label{sec:forward_modelling}

To compute the radial surface brightness (SB) profile of the disk for each individual galaxy in multiple bands, we use the kron ellipticity ($\epsilon$) and position angle (PA) provided in the HLF catalog. We then construct elliptical annuli (upto $2\times$ Kron radius)  centered on the centre of light in F814W filter of HST, to extract the radial profiles and associated errors.

To derive the rest-frame FUV profile from the UVIT/N242W image, first we subtract the background using the prepared Background maps \citep{Minima_stat,kanak_saha_AUDFCat}, then we mask foreground/background sources using the HLF 2.1 \citep{Whittaker_2019ApJS..244...16W} segmentation maps, convolved with a top-hat kernel of $2\times$ the N242W PSF FWHM as done in \cite{Pandey_Saha_Borthakur}.
The extracted rest-frame FUV and Ks profiles were corrected for cosmological dimming \citep{Tolman1930,Hogg_Kcorr} for further analysis. Additional discussion on cosmological dimming in context of expected XUV observation is presented in Appendix \ref{appendix:cosmological_corr}.

For modeling the intrinsic UV radial disk profiles convolved with the respective N242W PSF, we employ a forward-modeling approach similar to that in \cite{Pandey_Saha_Borthakur}. We use the astropy.modeling framework \citep{Astropy_2022ApJ...935..167A} to generate two-dimensional exponential disk models at the same pixel scale as the observed images. These models are convolved with the respective PSF and sampled using the same elliptical annuli to produce model 1D profiles.
We then fit these to the observed galaxy profiles using the least-squares routine from scipy.optimize \citep{2020SciPy-NMeth},
and the posterior likelihood distributions of disk model parameters are measured via MCMC fitting using the emcee package \citep{emcee}. Details on this modelling technique, along with tests, are presented in appendix \ref{Appendix:Forward modelling}, and results of the MCMC fitting for the XUV candidates are shown in \ref{Appendix:MCMC}

\section{XUV disk classification}
\label{sec:XUVClassify}

To characterize the extended ultraviolet (XUV) disk of sample galaxies, we follow the criteria outlined by  T07. We compare the intrinsic radial surface brightness (SB) profiles of the galaxies in the rest-frame far-ultraviolet (FUV) and $K_s$ bands, derived from the UVIT/N242W and JWST/F356W images, respectively. A surface density threshold of $3 \times 10^{-4}\ M_\odot\ \mathrm{yr}^{-1}\ \mathrm{kpc}^{-2}$, equivalent to $\mu_{\mathrm{FUV}} = 27.25$ mag arcsec$^{-2}$ is adopted to mark the SFR limit radius ($R_{SFR}$) in the intrinsic rest frame FUV SB model. In our study, we use the fitted intrinsic exponential disk model for the rest frame FUV to mark the 
corresponding $R_{SFR}$, indicated by the pink arrow and ellipses in Figures \ref{fig:Best_caseTypeII}, \ref{fig:images_andprofiles}, \ref{fig:Best_caseType_I} and \ref{fig:TypeICand}.

\subsection{\rm{Type II} XUV}
\label{sec:typeII}

For a galaxy to be classified as a Type II XUV disk, T07 imposes criteria on the properties of the low-surface-brightness (LSB) zone, defined as the region between the $K_{80}$ and $R_{\rm SFR}$ boundaries. Specifically:

\begin{itemize}
\item The area of the LSB zone ($S_{\rm LSB}$) must be at least seven times larger than the area enclosed by the $K_{80}$ contour ($S_{K80}$), i.e.,
$\frac{S_{\rm LSB}}{S_{K80}} \geq 7.$
\item The average $FUV - Ks$ color of the LSB zone must satisfy
$\mu_{\rm FUV} - \mu_{K_s} < 4~{\rm mag}$
indicating the presence of a relatively blue stellar population in the outer disk
\end{itemize}

\begin{figure*}[ht!]
\centering
\includegraphics[width=1\textwidth]{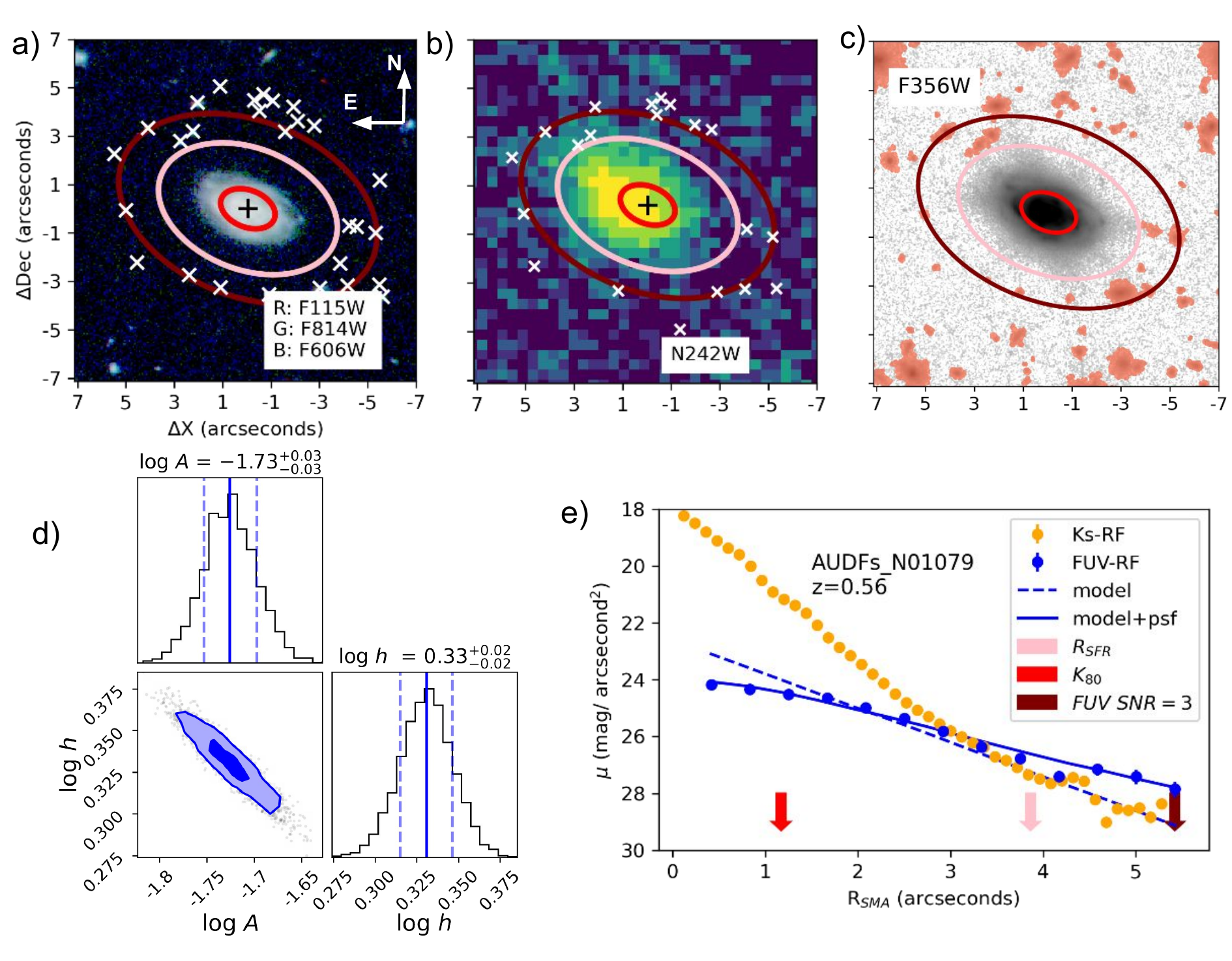}
\caption{
Example of a Type~II XUV disk candidate (AUDFs\_N01079).
\textbf{(a)} RGB composite (R: JWST/NIRCam F115W; G: HST/ACS F814W; B: HST/ACS F606W), with white crosses marking optical sources from the HLF and JADES DR2 catalog.
\textbf{(b)} UVIT N242W image.
\textbf{(c)} JWST/NIRCam F356W image, where red regions indicate nearby-source segmentation from the JADES DR2 catalog.
\textbf{(d)} MCMC corner plot for the rest-frame FUV disk model derived from N242W, where $A$ is the exponential disk amplitude (counts s$^{-1}$ arcsec$^{-2}$) and $h$ is the exponential scale length (pixels).
\textbf{(e)} Rest-frame $K_s$ (F356W) and FUV (N242W) surface brightness profiles, together with the best-fit exponential disk model for the FUV profile (\textbf{model:} The intrinsic exponential model and \textbf{model+psf:} PSF convolved intrinsic model), these SB profiles are corrected for foreground extinction and cosmological dimming.
In panels (a)--(c), the red ellipse marks the $K_{80}$ radius derived from F356W, the pink ellipse indicates the UV star-formation limit radius ($R_{\mathrm{SFR}}$) from the intrinsic FUV disk model, and the maroon ellipse in panels (b) and (c) shows the SNR$>3$ extent of the observed N242W surface brightness profile.
}
\label{fig:Best_caseTypeII}
\end{figure*}

The radius `$K_{80}$' encompassing $80\%$ of the total restframe Ks (F356W) flux is identified for all galaxies (example in  \ref{fig:Best_caseTypeII}). 
We measure color of LSB zone ($\mu_{\mathrm{FUV}} - \mu_{K_s}$), and ratio of size of the LSB zone and the $K_{80}$ zone ($S_{LSB}/S_{K80}$). 
The $\mu_{\mathrm{FUV}}$ is calculated from the best-fit exponential model obtained in the previous section, while $\mu_{Ks}$ is directly obtained from the F356W observation.

We present an example Type II XUV candidate, AUDFs\_N01079, in Figure~\ref{fig:Best_caseTypeII}, showing the N242W, F356W, and optical-band RGB images along with the best-fit intrinsic rest-frame FUV model. The rest-frame FUV surface brightness profile remains relatively flat and extended, while the $K_s$-band profile converges toward the FUV emission at large radii. The low-surface-brightness (LSB) region spans an area $\approx9.78$ times larger than that within the $K_{80}$ radius, and its average color, $m_{\rm FUV}-m_{K_s}\approx2.34$, indicates ongoing star formation in the outer disk.

Similar systems include AUDFs\_N01132, AUDFs\_N00711, and AUDFs\_N01529 (Figure~\ref{fig:images_andprofiles}), in which the UV emission is offset from the optical center, likely due to off-center UV-bright clumps. Since our analysis assumes azimuthal symmetry, such asymmetries are not fully captured, and more complex modeling would be required but is beyond the scope of this work given the limited depth and resolution of the UV data.

For AUDFs\_N01196, AUDFs\_N01271, and AUDFs\_N01361, the LSB regions are extended and UV bright but fall slightly below the formal Type II threshold, with $S_{\rm LSB}/S_{K80}\sim6.5$. Modest dust corrections in the outer disks would likely place these galaxies above the Type II criterion, and we therefore retain them as viable candidates. A similar case is AUDFs\_N01705, for which the relatively red LSB color ($m_{\rm FUV}-m_{K_s}\approx4.26$) is also likely influenced by dust attenuation.

The aforementioned properties of LSB region for the XUV disks are presented in the Table \ref{Tab:XUV_TII}. We note that the aforementioned interpretation of Type II features could depend on the choice of disk modeling, and more complex structural decompositions may yield different conclusions. 

\subsection{\rm{Type I} XUV}
\label{sec:typeI}

For a galaxy to be classified as Type I, T07 provides a criterion motivated by the M83 XUV detection \citep{Thilker_2005ApJ...619L..79T}, which is the presence of star-forming complexes beyond the $R_{SFR}$ radius, which don't have optical or IR counterparts. 
To identify the XUV Type I candidates, we run SExtractor on  N242W observations using the hot mode parameters in \cite{kanak_saha_AUDFCat}, but with high deblending, following the same methodology in \cite{Pandey_Saha_Borthakur}. The clumps identified beyond the $R_{SFR}$ radius are then matched with optical and IR counterparts from the HLF and JADES GOODS South catalogs (within one N242W-PSF FWHM radius: $1.2^{\prime\prime}$) to discard the possible contaminated detections. We keep the clumps with no optical or IR counterparts, and perform photometry of detected clumps on the N242W observation images, and discard the ones which have $SNR<3$. 

\begin{figure*}[ht!]
\centering
\includegraphics[width=1\textwidth]{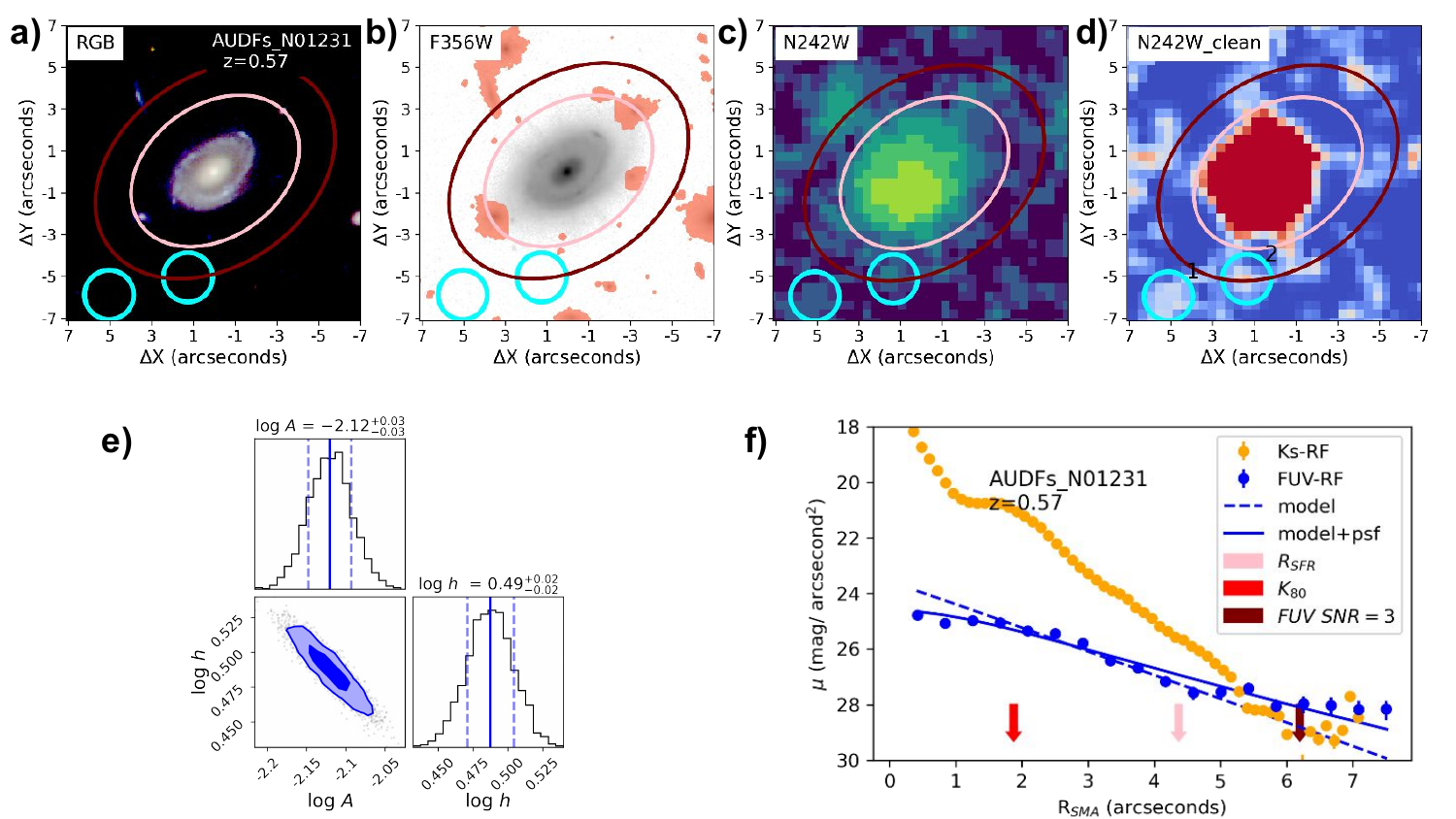}
\caption{
Example of a Type I XUV disk candidate (AUDFs\_N01231).
\textbf{(a)} RGB composite (R: JWST/NIRCam F115W; G: HST/ACS F814W; B: HST/ACS F606W), with white crosses marking optical sources from the HLF and JADES DR2 catalog.
\textbf{(b)} JWST/NIRCam F356W image, where red regions indicate nearby-source segmentation from the JADES DR2 catalog, with the clump regions detected in (c).
\textbf{(c)} UVIT N242W image, with cyan circles ($r=1.2''$) marking the isolated UV clump detections outside $R_{SFR}$.
\textbf{(d)} UVIT N242W image, with optical and IR contaminants removed using a PSF-matched segmentation map from HST and JWST. The color contrast is kept high to highlight the detected clumps with numbering next to the cyan apertures, corresponding to the clump number in table \ref{Tab:XUV_Clumps}.
\textbf{(e)} MCMC corner plot for the rest-frame FUV disk model derived from N242W, where $A$ is the exponential disk amplitude (counts s$^{-1}$ arcsec$^{-2}$) and $h$ is the exponential scale length (pixels).
\textbf{(f)} Rest-frame $K_s$ (F356W) and FUV (N242W) surface brightness profiles, together with the best-fit exponential disk model for the FUV profile (PSF-convolved and intrinsic).
In panels (a)--(d), the red ellipse marks the $K_{80}$ radius derived from F356W, the pink ellipse indicates the UV star-formation limit radius ($R_{\mathrm{SFR}}$) from the intrinsic FUV disk model, and the maroon ellipse in panels (b) and (c) shows the SNR$>3$ extent of the observed N242W surface brightness profile.
}
\label{fig:Best_caseType_I}
\end{figure*}

A representative Type I XUV candidate, AUDFs\_N01231, is shown in Figure~\ref{fig:Best_caseType_I}. This massive galaxy exhibits a star-forming ring in the inner disk, along with two UV-bright clumps detected in the outer disk beyond $R_{\rm SFR}$.

\begin{figure*}[ht!]
\centering
\includegraphics[trim=0cm 4.7cm 0cm 0cm,clip,width=0.8\textwidth]{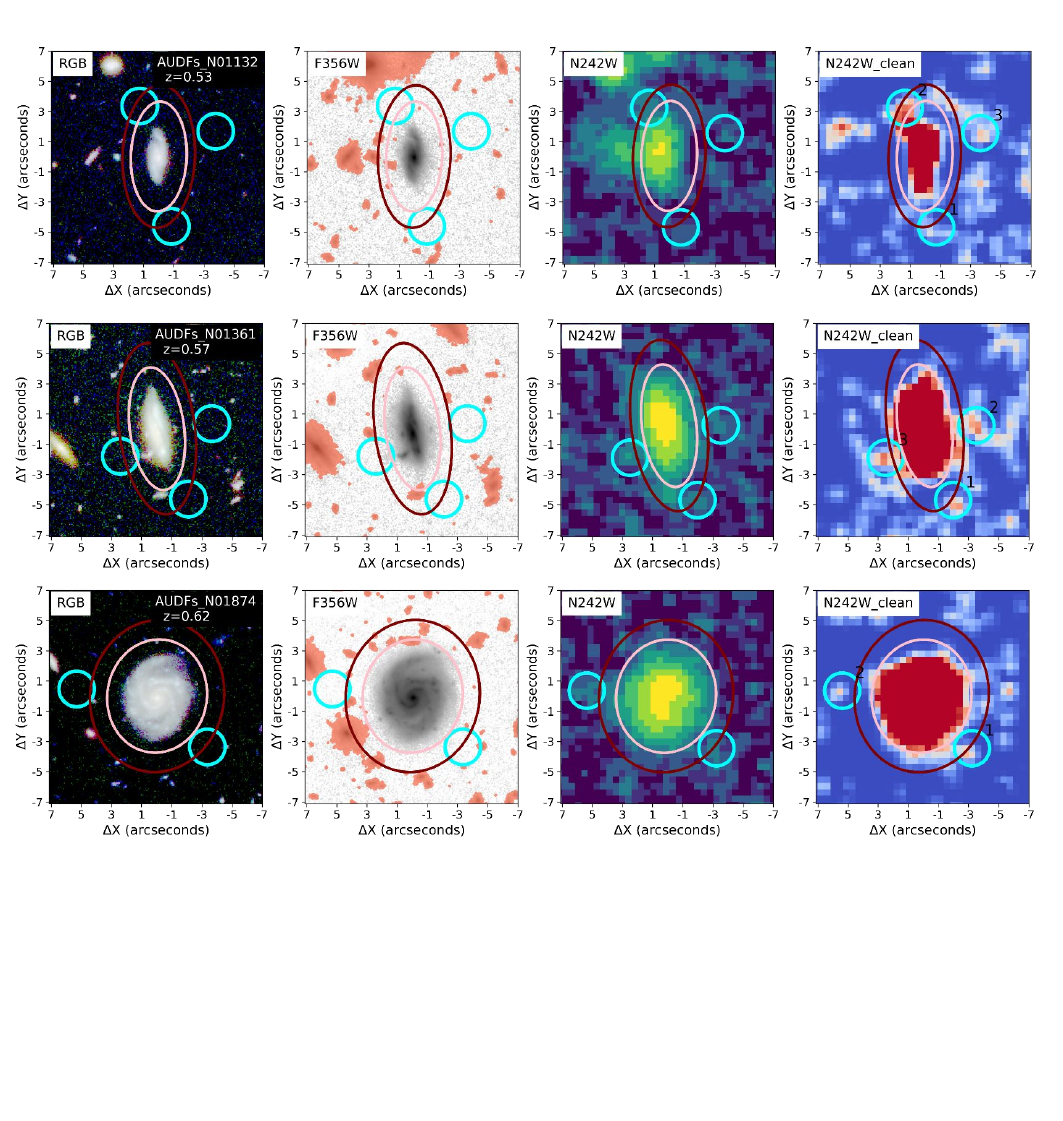}
\caption{Type~I XUV candidates from the NUV sample.
\textit{First column:} RGB composite (R: JWST/NIRCam F115W; G: HST/ACS F814W; B: HST/ACS F606W) 
\textit{Second column:} JWST/NIRCam F356W images, respectively, with red regions marking contaminating sources identified from the JADES DR-2 segmentation maps.
\textit{Third column:} UVIT-N242W images, highlighting UV clumps (with no optical counterparts) detected beyond the SFR limit radius $R_{\rm SFR}$ (pink ellipse). The maroon ellipse marks the $3\sigma$ SNR radius derived from the N242W surface brightness profile, indicating the effective UV extent. Detected clumps are shown with cyan apertures in Columns~1-4). The red ellipse marks the $K_{80}$ radius.
\textit{Fourth column:} Cleaned UVIT N242W images, with optical and IR contaminants removed using a PSF-matched segmentation map from HST and JWST. The color contrast is kept high to highlight the detected clumps with numbering next to the cyan apertures, corresponding to the clump number in table \ref{Tab:XUV_Clumps}. 
}
\label{fig:TypeICand}
\end{figure*}

Additional Type I candidates are presented in Figure~\ref{fig:TypeICand}. AUDFs\_N01132, already identified as a Type II candidate, also hosts three UV clumps beyond $R_{\rm SFR}$; the northeastern clump is likely affected by contamination from nearby sources, while the western and southern clumps lack optical counterparts. We identify a three outer-disk UV clumps in AUDFs\_N01361, and two UV clumps in AUDFs\_N01874. Although these latter clumps lie in regions with potential contamination, no contaminating optical sources are detected within a $1.2^{\prime\prime}$ radius from these UV clumps.

These detections are shown in Figure \ref{fig:Best_caseType_I} and \ref{fig:TypeICand}, with their clump features mentioned in Table \ref{Tab:XUV_Clumps} and disk features marked in Table \ref{Tab:XUV_TII}.

\begin{figure*}[ht]
\centering
\includegraphics[width=1\textwidth]{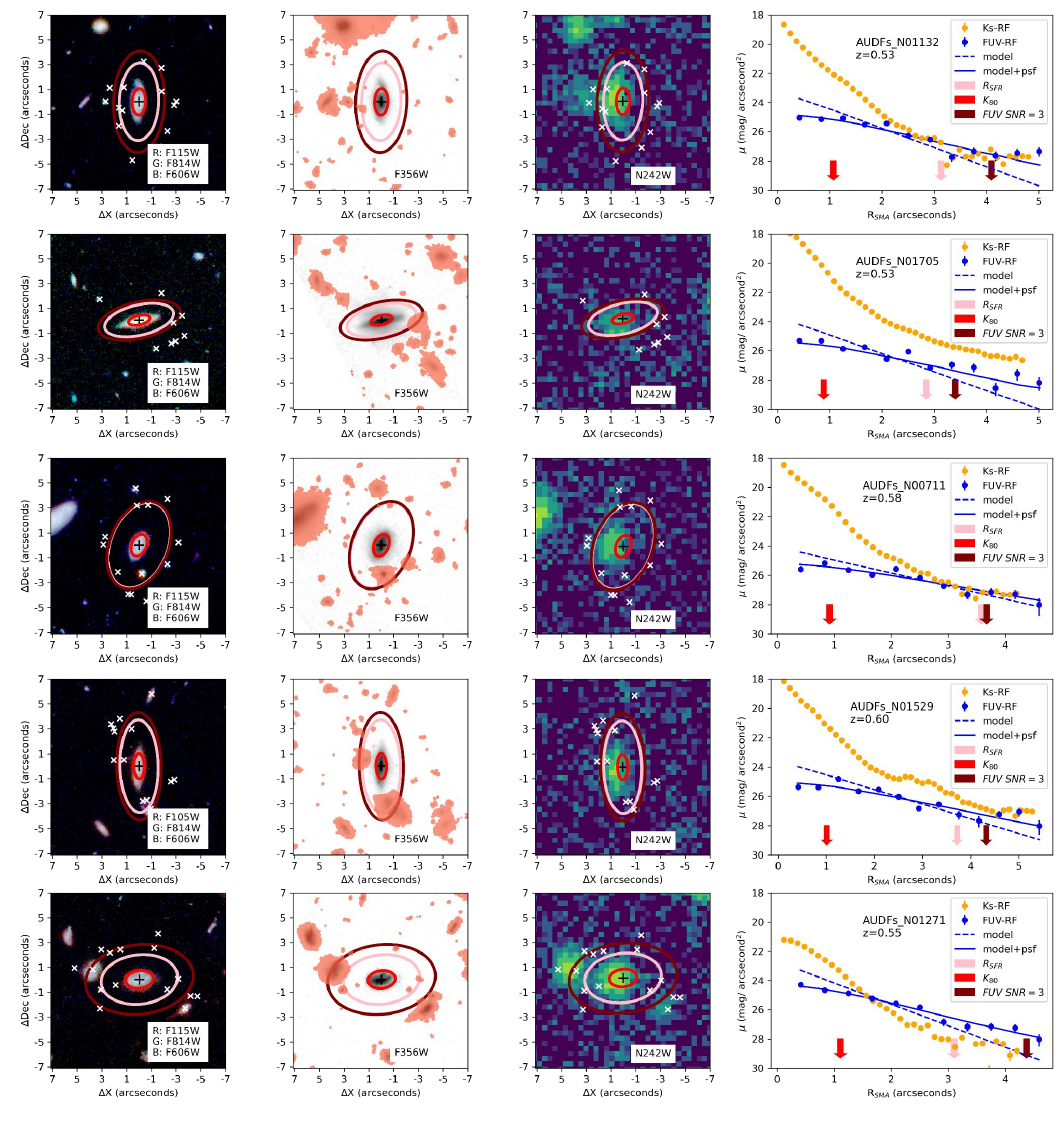}
\caption{Multiband observations of the Type II XUV detections, where 1st column shows RGB images (R:Nircam-F115W, except for AUDFs\_N01529 where R:ACS-F105W, G: ACS-F814W, B: ACS-F606W). 2nd column shows the NIRCam-F356W (rest frame-Ks) observations, with all other objects masked by a red region using the JADES DR2 segmentation map. 3rd Column shows UVIT-N242W, and 4th column shows the Surface Brightness profiles of these galaxies in F356W and N242W bands after cosmological correction. The inner red ellipse (red arrow in 4th column) marks the 80\% luminosity radius in rest frame Ks band, and the pink ellipse (pink arrow in 4th coulmn) shows the detected $R_{SFR}$ radius from the intrinsic disk fitting of restframe FUV from N242W. The maroon ellipse marks the 3 SNR radius of the observed N242W SB profile, and the white crosses in panel 1 and 3 represent the nearby contaminants from the JADES catalog.}
\label{fig:images_andprofiles}
\end{figure*}

\begin{figure*}[ht!]
\figurenum{\ref{fig:images_andprofiles}}  
\centering
\includegraphics[trim=0cm 11.5cm 0cm 0cm,clip,width=1\textwidth]{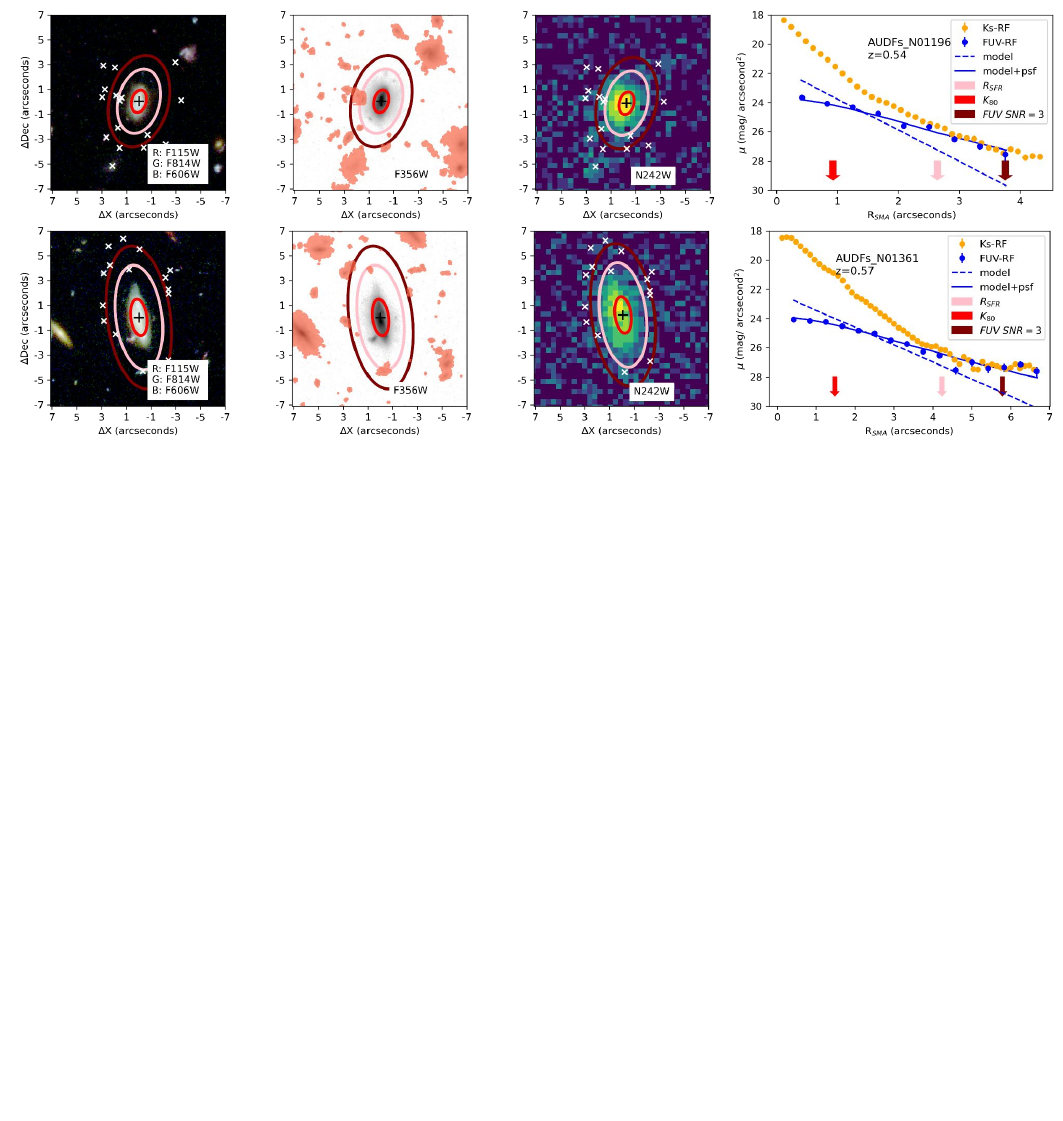}
\caption{Continued }
\label{fig:images_andprofiles_2}
\end{figure*}

\subsection{\rm{Robustness of XUV clump detection}}
\label{sec:clump}

Clump detection is performed following the procedure described in \citet{Pandey_Saha_Borthakur}. We adopt the hot-mode \texttt{SExtractor} configuration of \citet{kanak_saha_AUDFCat} on the N242W images, with modified parameters of \texttt{DETECT\_MINAREA} = 5 pixels and \texttt{DEBLEND\_MINCONT} = $5\times10^{-6}$ to improve sensitivity to faint and compact clumps in the XUV region. Optical counterparts are searched for within a $1.2\arcsec$ aperture, corresponding to the N242W PSF FWHM, and sources with clear HST/JWST counterparts at different redshifts are excluded. To associate clumps with the host galaxies, we further restrict detections to within $2R_{\rm SFR}$, corresponding to the typical radial extent of XUV disks. For overlapping detections within one PSF FWHM, only the more significant source is retained. The resulting clumps without optical counterparts are listed in Table~\ref{Tab:XUV_Clumps}.

\begin{figure}[ht!]
\centering
\includegraphics[width=1\columnwidth]{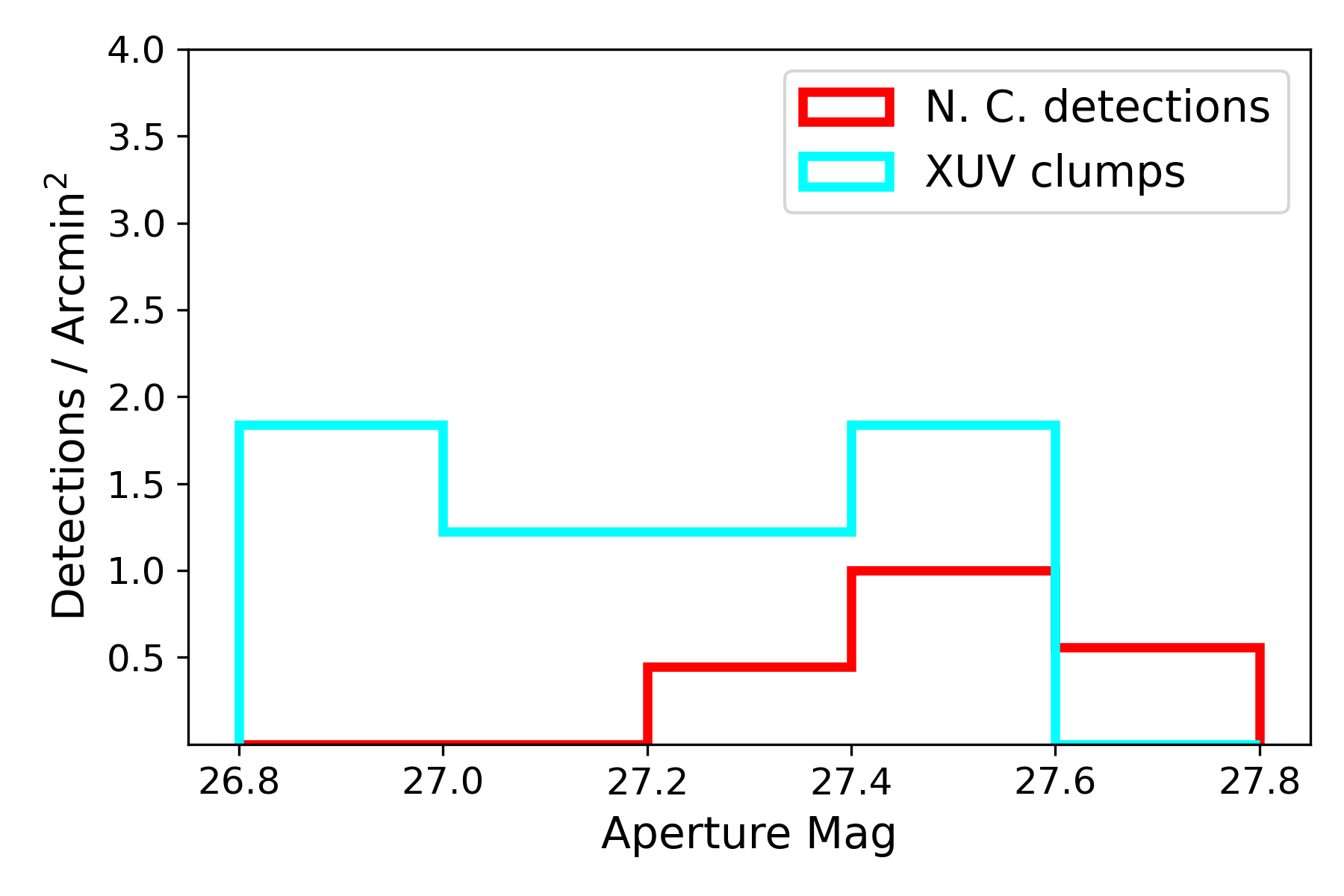}
\caption{ AB magnitude distributions: the cyan histogram shows UV clumps density detected in the total combined XUV region ($R_{SFR}<r<2R_{SFR}$) of galaxies, while the red histogram represents sources ($>$ 3 SNR) without HST counterparts (No Counterpart: N.C. detections) in the test region, used to assess the density of probable spurious detections.}
\label{fig:spurious_test}
\end{figure}

To assess the reliability of these detections, we perform the same spurious-source analysis described in \citet{Pandey_Saha_Borthakur}. Spurious sources are defined as noise fluctuations that satisfy our \texttt{SExtractor} detection criteria as apparent $>3\sigma$ sources. We test this using a $3\arcmin \times 3\arcmin$ region in the GOODS-South Deep field (Figure~\ref{fig:XUV_Distribution_Field}c). Optical sources are masked using the HST segmentation map convolved with a tophat kernel of radius comparable to the N242W PSF FWHM, after which \texttt{SExtractor} is run on the masked image. This yields 18 detections with magnitudes brighter than 27.73 and without optical counterparts. For the galaxy sample, clump searches are performed over all 39 parent galaxies within the radial range $R_{\rm SFR} < r < 2R_{\rm SFR}$, corresponding to a total search area of $\sim5881$ arcsec$^2$, in which we detect ten clumps. A comparison between the surface density of these $>3\sigma$ detections and the clump density within the galaxy search regions is presented in Figure~\ref{fig:spurious_test}.

\begin{table}[]
\begin{tabular}{lrrr}
\hline
\textbf{Galaxy ID} & \multicolumn{1}{l}{\textbf{Clump}} & \multicolumn{1}{l}{\textbf{SNR}} & \multicolumn{1}{l}{\textbf{$m_0$}} \\ \hline
AUDFs\_N01132 & 1 & 3.01 & 27.5 \\
 & 2 & 5.43 & 26.8 \\
 & 3 & 3.12 & 27.5 \\ \hline
AUDFs\_N01231 & 1 & 3.37 & 27.4 \\
 & 2 & 3.65 & 27.3 \\ \hline
AUDFs\_N01361 & 1 & 4.82 & 27.0 \\ 
& 2 & 4.61 & 27.0\\
& 3 & 5.42 & 26.8\\ \hline
AUDFs\_N01874 & 1 & 3.94 & 27.2 \\ 
 & 2 & 5.4 & 26.8 \\ \hline
\end{tabular}
\caption{The properties of detected clumps in XUV Type I candidates}
\label{Tab:XUV_Clumps}
\end{table}

\begin{table*}[]
\centering
\begin{tabular}{|c|c|c|c|c|c|c|c|}
\hline
\textbf{ID} & \textbf{Z} & \textbf{$\log(M_{*}/M_{\odot})$ } & \textbf{S$_{LSB}$/S$_{K80}$} & \textbf{$m_{FUV}-m_{Ks}$ (LSB)} & \textbf{Type II} & \textbf{Type I} (XUV Clumps)  \\ \hline
AUDFs$\_$N01079                           & 0.56                           & 9.95                              & $9.78\pm 0.39$                                  & $2.34\pm0.03$                                     & Y   &N                                 \\
AUDFs$\_$N01132                           & 0.53                           & 9.49                              & $10.6\pm 0.77$                                   & $1.87\pm0.04$                                        & Y   & Y  (3)                               \\
AUDFs$\_$N01705                          & 0.54                           & 9.79                              & $7.59\pm1.5$                                  & $4.26\pm0.06$                                    & C       &N                             \\
AUDFs$\_$N00711                           & 0.58                           & 9.81                              & $16.8\pm2.03$                                  & $2.41\pm0.05$                                     & Y       &N                             \\
AUDFs$\_$N01529                           & 0.60                           & 9.63                             & $14.6\pm1.65$                                   & $2.86\pm0.05$                                      & Y        & N                            \\ 

AUDFs$\_$N01361                         & 0.58                           & 9.93                              & $6.62\pm0.28$                                 & $2.73\pm0.03$   & C &Y (3)\\
AUDFs$\_$N01231                           & 0.51                           & 11.08                              & $4.48\pm0.4$                                   & $3.43\pm0.04$                                     & N        & Y (2)                           \\
AUDFs$\_$N01874                          & 0.62                           & 10.58                              & $3.34\pm0.2 $                                  & $2.81\pm 0.04$                                      & N        &Y (2)                           \\

AUDFs$\_$N01196                           & 0.54                           & 9.6                              & $6.51\pm 0.39  $                                 & $2.56\pm0.05$                                      & C        & N                            \\
AUDFs$\_$N01271                           & 0.55                           & 9.02                              & $6.5\pm0.56$                                   & $0.26\pm0.05$                                     & C    & N                                                                                         \\ \hline
\end{tabular}

\caption{List of XUV candidates and their classification results, where `Y' indicates that the galaxy satisfies the XUV disk criteria, `N' indicates that it does not, and `C' indicates that it is close to the classification limit, and hence retained as viable XUV candidates and named as `UV brights'. For the Candidates marked with `C' in the Type II classification criteria adopting realistic dust attenuation models for the outer disks would likely reclassify these systems as Type II XUV galaxies. \textbf{log (M$_*$/M$_{\odot}$)} for all the galaxies are taken directly from \cite{2016Momcheva_3dhst}. }
\label{Tab:XUV_TII}
\end{table*}
\vspace{0.3cm}

\subsection{\rm{The T07 Classification and Alternative Definitions}}
\label{sec:XUValternative}

Although the classification of XUV disks proposed by \citet{Thilker_2007ApJS..173..538T} provides a widely adopted framework for identifying extended UV emission, it is not necessarily exhaustive in capturing the diversity of outer-disk star formation in galaxies.
Subsequent studies have adopted modified or used alternative criteria for identifying extended UV emission, reflecting differences in galaxy morphology, observational resolution, and the specific characteristics of the UV structures being investigated . For e.g., \citealt{Lemoinas2011} and \citealt{Moffett2012} used the UV SFR limit similar to Thilker, but modify the criteria to use `r' band observations, \cite{2021ApJPadave} used break in the surface brightness profiles of NGC 3344 to determine XUV region, and \cite{2022NaturBorgohain} use the 3 SNR radius from HST optical filters to distinguish between XUV and optical regions in target galaxies. In particular, the strict morphological and spatial requirements of the original classification may not be equally applicable across samples with different observational characteristics. This is particularly relevant for our intermediate-redshift sample, where the limited spatial resolution may affect the identification of individual UV-bright complexes and the distinction between structured and diffuse emission. Consequently, while we use the T07 criteria as a reference for identifying XUV candidates, we recognize that the observed extended UV structures may represent a broader range of outer-disk star formation morphologies than those encompassed by the original classification.

\section{Comparison with PSF-Matched HST and JWST Observations}
\label{sec:Disk_profiles}

To assess the presence of extended UV (XUV) features without relying on explicit disk modeling, we directly compare the observed N242W surface brightness (SB) profile with those derived from restframe optical and IR imaging from HST and JWST using the filters shown in figure \ref{fig:XUV_Distribution_Field}a. All comparison images are PSF-matched to the N242W resolution. The matching kernels are constructed using \texttt{photutils} \citep{Photutils_2022zndo....596036B}, following the procedure described in \citet{Pandey_Saha_Borthakur}.

\begin{figure*}[ht!]
\centering
\includegraphics[width=1.0\textwidth]{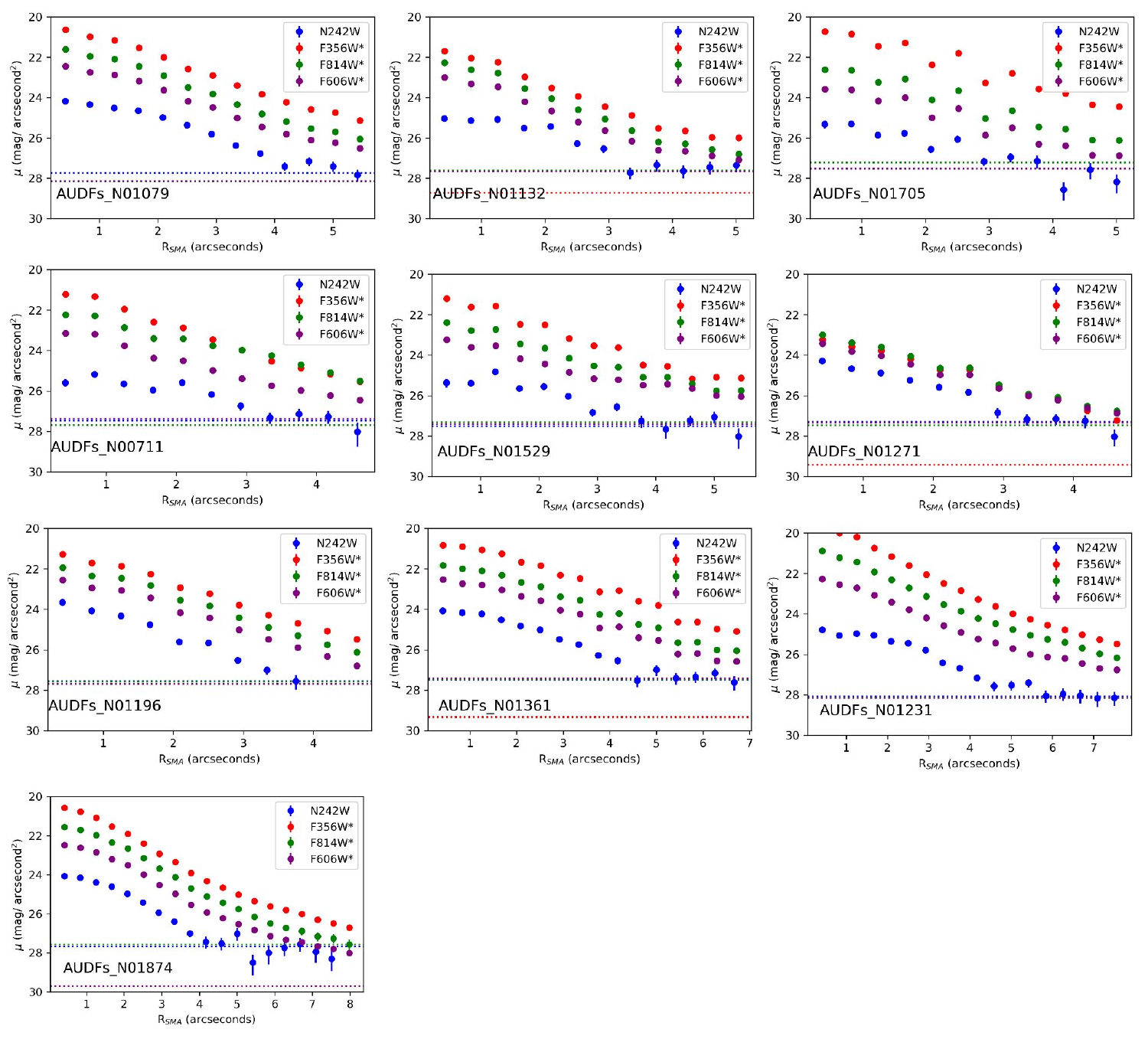}
\caption{ Comparison of the UVIT N242W surface brightness (SB) profile with those derived from N242W PSF-matched HST filters (F814W and F606W) and the JWST F356W filter. The transmission function of these filters are shown in figure \ref{fig:XUV_Distribution_Field}a. The asterisk (*) denotes profiles that have been PSF-matched to the UVIT N242W resolution. The horizontal dashed lines indicates the $3\sigma$ SB limit beyond which the extracted profiles are no longer reliable.  }
\label{fig:XUV_check_HST}
\end{figure*}

The resulting UVIT/N242W PSF-matched SB profiles are shown alongside the native N242W profile in Figure~\ref{fig:XUV_check_HST}. The $3\sigma$ SB limits are estimated using the corresponding sigma/weight maps. For some galaxies, the $3\sigma$ limit in the JWST/F356W band reaches surface brightness levels fainter than $\sim30$ mag arcsec$^{-2}$.

A direct comparison between the N242W profile and the PSF-matched optical and IR profiles does not reveal clear evidence for extended XUV emission in this sample, as the N242W Surface brightness profile for all galaxies reaches its $3\sigma$ limit before the HST(F606W* and F814W*) and JWST(F356W) counterparts.
This absence may reflect the combined effects of the relatively coarse resolution and limited depth of the UVIT data. 

\section{Discussion} \label{sec:discussion}

\subsection{Disk modelling and robustness of detection}
Because the point-spread function (PSF; FWHM $\approx 1.2''$) is comparable to the half-light radii of the galaxies ($\sim2$–$4''$), direct photometric decomposition would bias the inferred outer disk scalelengths toward larger values. We therefore adopt a forward-modeling approach, in which model surface brightness profiles are convolved with the empirical PSF prior to comparison with the data.

Tests using simulated mock disks (Appendix~\ref{Appendix:Forward modelling}) demonstrate that this procedure reliably recovers disk scalelengths and total fluxes for galaxies within our selection criteria. This validates the forward-modeling framework as an effective method for identifying XUV disk candidates in moderate-resolution UV datasets and provides a reproducible approach for future surveys.

For simplicity, we model the galaxies as single-exponential disks. However, more complex multi-component parameterizations, such as Sersic+exponential or Sersic+double-exponential models \citep{Suchira2024}, are likely more appropriate for capturing features associated with XUV disks. In practice, however, the limited spatial resolution restricts our ability to robustly recover multiple structural components.

From the comparison of the N242W surface brightness profiles with UVIT PSF-matched HST and JWST observations, we do not find clear evidence for a UV excess and therefore cannot robustly confirm the presence of XUV features based solely on single-disk models. Nevertheless, we identify these systems as viable XUV disk candidates at intermediate redshift. In particular, the presence of UV clumps in the outer regions of the Type I candidates serves as a strong and reliable observational tracer of XUV activity.

\subsection{Comparison with local XUV populations}

When compared to nearby samples from GALEX (e.g. \citealt{Thilker_2007ApJS..173..538T,Lemoinas2011,Gil_de_paz_2005,Boissier2008}), our intermediate-redshift galaxies exhibit similarly extended radial UV profiles. The detected XUV disk candidates in our sample correspond to an $\approx 25\%$ fraction of the total population, which is comparable to the fraction of XUV disks found in local universe.

\begin{figure*}[ht]
    \centering
    \includegraphics[width=1.5\columnwidth]{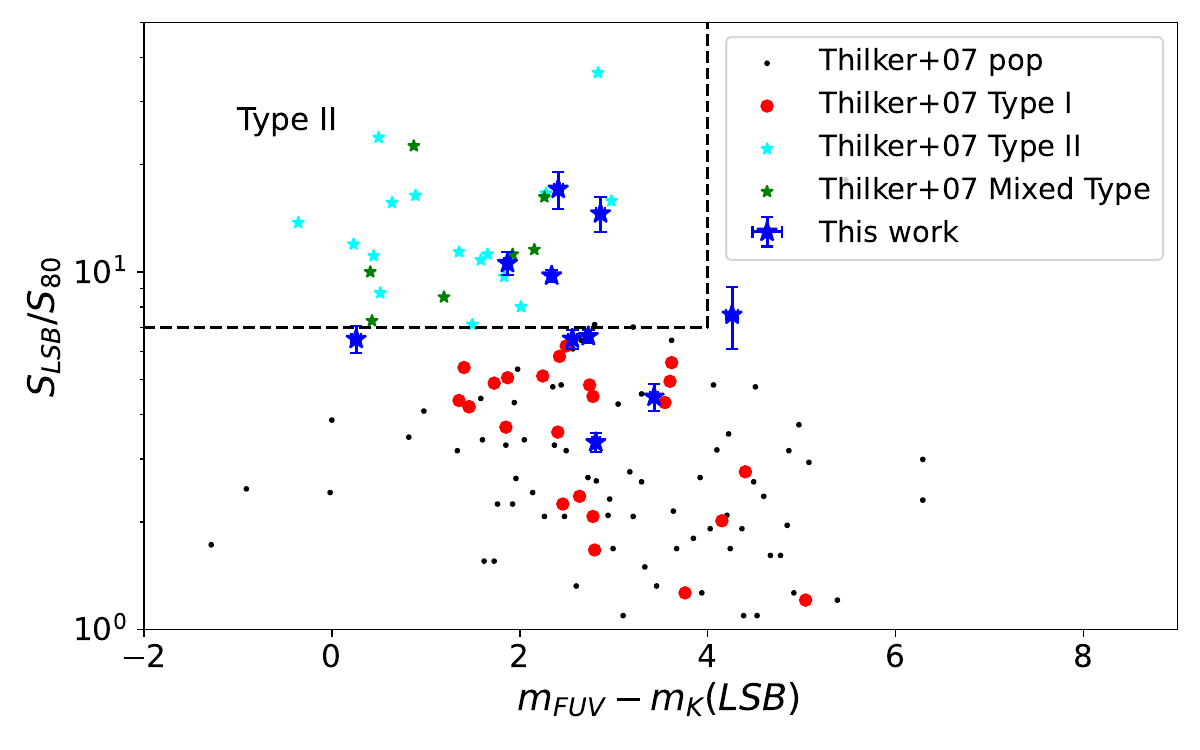}
    \caption{Comparison of low surface brightness (LSB) disk properties for our XUV candidate sample and the T07 sample, showing the area ratio $S_{\mathrm{LSB}}/S_{K80}$ as a function of the LSB-region color $(m_{\mathrm{FUV}} - m_{Ks})$. The black dotted line indicates the Type~II XUV classification threshold defined by T07. The Mixed Type XUV in T07 sample are galaxies which fit both the Type I and Type II criterion. }
    \label{fig:Type-II_class}
\end{figure*}

Compared to the local XUV population, the scatter in disk physical parameters, specifically $S_{\rm LSB}/S_{K80}$ versus $m_{\rm FUV}-m_{K}$ (LSB; Figure~\ref{fig:Type-II_class}) for our XUV candidates is consistent with that reported by T07. This similarity in structural properties between local XUV disks and those at $z\approx0.55$ suggests that the physical mechanisms driving outer-disk star formation, such as radial gas inflow, minor accretion, and stellar migration, likely have remained unchanged over the past $\sim5$ Gyr.

\subsection{Implications for disk evolution}

The confirmed detection of XUV disks at these intermediate redshift would reinforce the idea that disk galaxies grow steadily through extended, low-level star formation in their outskirts.
These systems represent the transitional phase between the actively growing disks at $z \gtrsim 1$ and the more quiescent spirals seen locally.

Follow-up observations of this sample, particularly with spatially resolved UV broadband observations and spectroscopy, can test for metallicity gradients that would further support a scenario of recent gas inflow.
Linking the XUV candidate catalog with upcoming H I surveys (e.g. MeerKAT, SKA) will help connect the neutral-gas reservoirs to the observed UV emission and provide a more complete view of outer-disk star formation.

\section{Conclusions and Summary}

The incidence of XUV disks in the local Universe has been investigated in several studies, although the reported fractions depend on the adopted selection criteria and sample characteristics. \citet{Thilker_2007ApJS..173..538T} identified XUV features in approximately 30\% of their sample of nearby galaxies (Disk galaxies at $z\leq0.01$), with Type I systems accounting for $\gtrsim20\%$ and Type II systems for approximately 10\%. A subsequent study by \citet{Lemoinas2011}, based on a larger and more broadly selected sample (All galaxies observed within $z\approx$0.01-0.05), reported XUV disk frequencies ranging from 4-14\% across the full sample, increasing to approximately 20\% in the nearest subsample. These differences highlight the importance of sample selection, imaging depth, and classification criteria when estimating the incidence of XUV emission.

At intermediate redshifts, observations with AstroSat/UVIT have begun to extend this investigation beyond the local Universe. \citet{2022NaturBorgohain} reported extended FUV emission in a sample of 11 blue compact dwarf galaxies at $z=0.1$-$0.24$, with ten systems exhibiting extended FUV profiles than their optical counterparts. More recently, \citet{Pandey_Saha_Borthakur} reported an XUV disk in a massive spiral galaxy at $z=0.67$, exhibiting both Type I and Type II characteristics. Together with the candidates identified in the present study at $z=0.45$-$0.65$, these observations demonstrate that extended UV emission occurs across different galaxy populations at intermediate redshifts, from blue compact dwarfs to massive spiral systems. Although the available studies do not yet constitute a homogeneous statistical sample from which the cosmic incidence of XUV disks can be determined, they establish an emerging population of intermediate-redshift galaxies with extended UV emission. This study provides an observational basis for investigating the prevalence of outer-disk star formation and its connection to the growth and assembly of galaxy disks over cosmic time.

The key takeaway points from this article are presented below.

\begin{itemize}
    \item We identify 10 XUV candidate galaxies at intermediate redshift (z=0.45 to 0.65) within the JADES DR2 footprint in the GOODS South region, using deep UVIT N242W observations. 
    
    \item We have calculated the XUV candidate fraction of galaxies for redshift z=0.45 to 0.65, and this fraction comes out to be $\sim25\%$
    
    \item  The detection of Type I XUV features in four galaxies corresponds to a Type I XUV fraction of $\sim10\%$ within our sample at this redshift range ($z\sim0.45-0.65$). This fraction is lower than the $\sim20\%$ Type I XUV fraction reported for local galaxies. However, identifying Type I XUV features at these redshifts is observationally challenging because the limited spatial resolution reduces our sensitivity to faint star-forming clumps in the outer disk. Consequently, the measured fraction should be regarded as a lower limit and may underestimate the true incidence of Type I XUV disks at these redshifts.

\end{itemize}


\bibliography{sample631}{}

@ARTICLE{Dong_2008,
       author = {{Dong}, Hui and {Calzetti}, Daniela and {Regan}, Michael and {Thilker}, David and {Bianchi}, Luciana and {Meurer}, Gerhardt R. and {Walter}, Fabian},
        title = "{Spitzer Observations of Star Formation in the Extreme Outer Disk of M83 (NGC5236)}",
      journal = {\aj},
         year = 2008,
        month = jul,
       volume = {136},
       number = {1},
        pages = {479-497},
          doi = {10.1088/0004-6256/136/1/479},
archivePrefix = {arXiv},
       eprint = {0804.3632},
 primaryClass = {astro-ph},
       adsurl = {https://scixplorer.org/abs/2008AJ....136..479D}
}

@ARTICLE{2015Lopez_sanchez,
       author = {{L{\'o}pez-S{\'a}nchez}, {\'A}. R. and {Westmeier}, T. and {Esteban}, C. and {Koribalski}, B.~S.},
        title = "{Ionized gas in the XUV disc of the NGC 1512/1510 system}",
      journal = {\mnras},
         year = 2015,
        month = jul,
       volume = {450},
       number = {4},
        pages = {3381-3409},
          doi = {10.1093/mnras/stv703},
       adsurl = {https://ui.adsabs.harvard.edu/abs/2015MNRAS.450.3381L}
}

@ARTICLE{2021Byun,
       author = {{Byun}, Woowon and {Sheen}, Yun-Kyeong and {Seon}, Kwang-Il and {Ho}, Luis C. and {Lee}, Joon Hyeop and {Jeong}, Hyunjin and {Kim}, Sang Chul and {Park}, Byeong-Gon and {Lee}, Yongseok and {Cha}, Sang-Mok and {Ko}, Jongwan and {Kim}, Minjin},
        title = "{KMTNet Nearby Galaxy Survey. III. Deficient H{\ensuremath{\alpha}} Flux in the Extended Disks of Spiral Galaxies}",
      journal = {\apj},
         year = 2021,
        month = sep,
       volume = {918},
       number = {2},
          eid = {82},
        pages = {82},
          doi = {10.3847/1538-4357/ac0f00},
archivePrefix = {arXiv},
       eprint = {2106.14363},
 primaryClass = {astro-ph.GA},
       adsurl = {https://ui.adsabs.harvard.edu/abs/2021ApJ...918...82B}
}

@ARTICLE{2025Bernaud,
       author = {{Bernaud}, E. and {Boissier}, S. and {Junais} and {Ma{\l}ek}, K. and {Hugot}, E. and {Galaz}, G.},
        title = "{Characterizing the outer disk of extended-UV galaxies in the optical domain with deep surveys}",
      journal = {\aap},
         year = 2025,
        month = aug,
       volume = {700},
          eid = {A56},
        pages = {A56},
          doi = {10.1051/0004-6361/202555273},
archivePrefix = {arXiv},
       eprint = {2506.11568},
 primaryClass = {astro-ph.GA},
       adsurl = {https://ui.adsabs.harvard.edu/abs/2025A&A...700A..56B}
}

@ARTICLE{Pandey_Saha_Borthakur,
       author = {{Pandey}, Pushpak and {Saha}, Kanak and {Borthakur}, Sanchayeeta},
        title = "{AstroSat UV Deep Field ─ IV. An extended UV disc around a massive spiral galaxy at z = 0.67}",
      journal = {\mnras},
         year = 2026,
        month = jun,
       volume = {549},
       number = {2},
          eid = {stag917},
        pages = {stag917},
          doi = {10.1093/mnras/stag917},
archivePrefix = {arXiv},
       eprint = {2601.06581},
 primaryClass = {astro-ph.GA},
       adsurl = {https://ui.adsabs.harvard.edu/abs/2026MNRAS.549ag917P}
}

@ARTICLE{emcee,
       author = {{Foreman-Mackey}, Daniel and {Hogg}, David W. and {Lang}, Dustin and {Goodman}, Jonathan},
        title = "{emcee: The MCMC Hammer}",
      journal = {\pasp},
         year = 2013,
        month = mar,
       volume = {125},
       number = {925},
        pages = {306},
          doi = {10.1086/670067},
archivePrefix = {arXiv},
       eprint = {1202.3665},
 primaryClass = {astro-ph.IM},
       adsurl = {https://ui.adsabs.harvard.edu/abs/2013PASP..125..306F}
}

@ARTICLE{Einstein_2023b,
       author = {{Eisenstein}, Daniel J. and {Johnson}, Benjamin D. and {Robertson}, Brant and {Tacchella}, Sandro and {Hainline}, Kevin and {Jakobsen}, Peter and {Maiolino}, Roberto and {Bonaventura}, Nina and {Bunker}, Andrew J. and {Cameron}, Alex J. and {Cargile}, Phillip A. and {Curtis-Lake}, Emma and {Hausen}, Ryan and {Pusk{\'a}s}, D{\'a}vid and {Rieke}, Marcia and {Sun}, Fengwu and {Willmer}, Christopher N.~A. and {Willott}, Chris and {Alberts}, Stacey and {Arribas}, Santiago and {Baker}, William M. and {Baum}, Stefi and {Bhatawdekar}, Rachana and {Carniani}, Stefano and {Charlot}, Stephane and {Chen}, Zuyi and {Chevallard}, Jacopo and {Curti}, Mirko and {DeCoursey}, Christa and {D'Eugenio}, Francesco and {de Graaff}, Anna and {Egami}, Eiichi and {Helton}, Jakob M. and {Ji}, Zhiyuan and {Jones}, Gareth C. and {Kumari}, Nimisha and {L{\"u}tzgendorf}, Nora and {Laseter}, Isaac and {Looser}, Tobias J. and {Lyu}, Jianwei and {Maseda}, Michael V. and {Nelson}, Erica and {Parlanti}, Eleonora and {Rauscher}, Bernard J. and {Rawle}, Tim and {Rieke}, George and {Rix}, Hans-Walter and {Rujopakarn}, Wiphu and {Sandles}, Lester and {Saxena}, Aayush and {Scholtz}, Jan and {Sharpe}, Katherine and {Shivaei}, Irene and {Simmonds}, Charlotte and {Smit}, Renske and {Topping}, Michael W. and {{\"U}bler}, Hannah and {Venturi}, Giacomo and {Williams}, Christina C. and {Witstok}, Joris and {Woodrum}, Charity},
        title = "{The JADES Origins Field: A New JWST Deep Field in the JADES Second NIRCam Data Release}",
      journal = {\apjs},
         year = 2025,
        month = dec,
       volume = {281},
       number = {2},
          eid = {50},
        pages = {50},
          doi = {10.3847/1538-4365/ae1137},
archivePrefix = {arXiv},
       eprint = {2310.12340},
 primaryClass = {astro-ph.GA},
       adsurl = {https://ui.adsabs.harvard.edu/abs/2025ApJS..281...50E}
}

@ARTICLE{Boissier2008,
       author = {{Boissier}, S. and {Gil de Paz}, A. and {Boselli}, A. and {Buat}, V. and {Madore}, B. and {Chemin}, L. and {Balkowski}, C. and {Amram}, P. and {Carignan}, C. and {van Driel}, W.},
        title = "{GALEX Observations of Low Surface Brightness Galaxies: UV Color and Star Formation Efficiency}",
      journal = {\apj},
         year = 2008,
        month = jul,
       volume = {681},
       number = {1},
        pages = {244-257},
          doi = {10.1086/588580},
archivePrefix = {arXiv},
       eprint = {0803.3877},
 primaryClass = {astro-ph},
       adsurl = {https://ui.adsabs.harvard.edu/abs/2008ApJ...681..244B}
}

@ARTICLE{Illingworth2016,
       author = {{Illingworth}, Garth and {Magee}, Daniel and {Bouwens}, Rychard and {Oesch}, Pascal and {Labbe}, Ivo and {van Dokkum}, Pieter and {Whitaker}, Katherine and {Holden}, Bradford and {Franx}, Marijn and {Gonzalez}, Valentino},
        title = "{The Hubble Legacy Fields (HLF-GOODS-S) v1.5 Data Products: Combining 2442 Orbits of GOODS-S/CDF-S Region ACS and WFC3/IR Images}",
      journal = {arXiv e-prints},
         year = 2016,
        month = jun,
          eid = {arXiv:1606.00841},
        pages = {arXiv:1606.00841},
          doi = {10.48550/arXiv.1606.00841},
archivePrefix = {arXiv},
       eprint = {1606.00841},
 primaryClass = {astro-ph.GA},
       adsurl = {https://ui.adsabs.harvard.edu/abs/2016arXiv160600841I}
}

@ARTICLE{Tolman1930,
       author = {{Tolman}, Richard C.},
        title = "{On the Estimation of Distances in a Curved Universe with a Non-Static Line Element}",
      journal = {Proceedings of the National Academy of Science},
         year = 1930,
        month = jul,
       volume = {16},
       number = {7},
        pages = {511-520},
          doi = {10.1073/pnas.16.7.511},
       adsurl = {https://ui.adsabs.harvard.edu/abs/1930PNAS...16..511T}
}

@ARTICLE{Szomoru2011,
       author = {{Szomoru}, Daniel and {Franx}, Marijn and {Bouwens}, Rychard J. and {van Dokkum}, Pieter G. and {Labb{\'e}}, Ivo and {Illingworth}, Garth D. and {Trenti}, Michele},
        title = "{Morphological Evolution of Galaxies from Ultra-deep Hubble Space Telescope Wide Field Camera 3 Imaging: The Hubble Sequence at z \raisebox{-0.5ex}\textasciitilde 2}",
      journal = {\apjl},
         year = 2011,
        month = jul,
       volume = {735},
       number = {1},
          eid = {L22},
        pages = {L22},
          doi = {10.1088/2041-8205/735/1/L22},
archivePrefix = {arXiv},
       eprint = {1106.1641},
 primaryClass = {astro-ph.CO},
       adsurl = {https://ui.adsabs.harvard.edu/abs/2011ApJ...735L..22S}
}

@ARTICLE{Patel2013,
       author = {{Patel}, Shannon G. and {Fumagalli}, Mattia and {Franx}, Marijn and {van Dokkum}, Pieter G. and {van der Wel}, Arjen and {Leja}, Joel and {Labb{\'e}}, Ivo and {Brammer}, Gabriel and {Skelton}, Rosalind E. and {Momcheva}, Ivelina and {Whitaker}, Katherine E. and {Lundgren}, Britt and {Muzzin}, Adam and {Quadri}, Ryan F. and {Nelson}, Erica June and {Wake}, David A. and {Rix}, Hans-Walter},
        title = "{The Structural Evolution of Milky-Way-like Star-forming Galaxies since z \raisebox{-0.5ex}\textasciitilde 1.3}",
      journal = {\apj},
         year = 2013,
        month = dec,
       volume = {778},
       number = {2},
          eid = {115},
        pages = {115},
          doi = {10.1088/0004-637X/778/2/115},
archivePrefix = {arXiv},
       eprint = {1304.2395},
 primaryClass = {astro-ph.CO},
       adsurl = {https://ui.adsabs.harvard.edu/abs/2013ApJ...778..115P}
}

@ARTICLE{Shibuya2015,
       author = {{Shibuya}, Takatoshi and {Ouchi}, Masami and {Harikane}, Yuichi},
        title = "{Morphologies of {\ensuremath{\sim}}190,000 Galaxies at z = 0-10 Revealed with HST Legacy Data. I. Size Evolution}",
      journal = {\apjs},
         year = 2015,
        month = aug,
       volume = {219},
       number = {2},
          eid = {15},
        pages = {15},
          doi = {10.1088/0067-0049/219/2/15},
archivePrefix = {arXiv},
       eprint = {1503.07481},
 primaryClass = {astro-ph.GA},
       adsurl = {https://ui.adsabs.harvard.edu/abs/2015ApJS..219...15S}
}

@ARTICLE{Nelson2016,
       author = {{Nelson}, Erica June and {van Dokkum}, Pieter G. and {F{\"o}rster Schreiber}, Natascha M. and {Franx}, Marijn and {Brammer}, Gabriel B. and {Momcheva}, Ivelina G. and {Wuyts}, Stijn and {Whitaker}, Katherine E. and {Skelton}, Rosalind E. and {Fumagalli}, Mattia and {Hayward}, Christopher C. and {Kriek}, Mariska and {Labb{\'e}}, Ivo and {Leja}, Joel and {Rix}, Hans-Walter and {Tacconi}, Linda J. and {van der Wel}, Arjen and {van den Bosch}, Frank C. and {Oesch}, Pascal A. and {Dickey}, Claire and {Ulf Lange}, Johannes},
        title = "{Where Stars Form: Inside-out Growth and Coherent Star Formation from HST H{\ensuremath{\alpha}} Maps of 3200 Galaxies across the Main Sequence at 0.7 < z < 1.5}",
      journal = {\apj},
         year = 2016,
        month = sep,
       volume = {828},
       number = {1},
          eid = {27},
        pages = {27},
          doi = {10.3847/0004-637X/828/1/27},
archivePrefix = {arXiv},
       eprint = {1507.03999},
 primaryClass = {astro-ph.GA},
       adsurl = {https://ui.adsabs.harvard.edu/abs/2016ApJ...828...27N}
}

@ARTICLE{Whitaker2014,
       author = {{Whitaker}, Katherine E. and {Franx}, Marijn and {Leja}, Joel and {van Dokkum}, Pieter G. and {Henry}, Alaina and {Skelton}, Rosalind E. and {Fumagalli}, Mattia and {Momcheva}, Ivelina G. and {Brammer}, Gabriel B. and {Labb{\'e}}, Ivo and {Nelson}, Erica J. and {Rigby}, Jane R.},
        title = "{Constraining the Low-mass Slope of the Star Formation Sequence at 0.5 < z < 2.5}",
      journal = {\apj},
         year = 2014,
        month = nov,
       volume = {795},
       number = {2},
          eid = {104},
        pages = {104},
          doi = {10.1088/0004-637X/795/2/104},
archivePrefix = {arXiv},
       eprint = {1407.1843},
 primaryClass = {astro-ph.GA},
       adsurl = {https://ui.adsabs.harvard.edu/abs/2014ApJ...795..104W}
}

@ARTICLE{Madau2014,
       author = {{Madau}, Piero and {Dickinson}, Mark},
        title = "{Cosmic Star-Formation History}",
      journal = {\araa},
         year = 2014,
        month = aug,
       volume = {52},
        pages = {415-486},
          doi = {10.1146/annurev-astro-081811-125615},
archivePrefix = {arXiv},
       eprint = {1403.0007},
 primaryClass = {astro-ph.CO},
       adsurl = {https://ui.adsabs.harvard.edu/abs/2014ARA&A..52..415M}
}

@ARTICLE{Wang2011,
       author = {{Wang}, Jing and {Kauffmann}, Guinevere and {Overzier}, Roderik and {Catinella}, Barbara and {Schiminovich}, David and {Heckman}, Timothy M. and {Moran}, Sean M. and {Haynes}, Martha P. and {Giovanelli}, Riccardo and {Kong}, Xu},
        title = "{The GALEX Arecibo SDSS survey - III. Evidence for the inside-out formation of Galactic discs}",
      journal = {\mnras},
         year = 2011,
        month = apr,
       volume = {412},
       number = {2},
        pages = {1081-1097},
          doi = {10.1111/j.1365-2966.2010.17962.x},
archivePrefix = {arXiv},
       eprint = {1011.0829},
 primaryClass = {astro-ph.CO},
       adsurl = {https://ui.adsabs.harvard.edu/abs/2011MNRAS.412.1081W}
}

@ARTICLE{MunozMateos2007,
       author = {{Mu{\~n}oz-Mateos}, J.~C. and {Gil de Paz}, A. and {Boissier}, S. and {Zamorano}, J. and {Jarrett}, T. and {Gallego}, J. and {Madore}, B.~F.},
        title = "{Specific Star Formation Rate Profiles in Nearby Spiral Galaxies: Quantifying the Inside-Out Formation of Disks}",
      journal = {\apj},
         year = 2007,
        month = apr,
       volume = {658},
       number = {2},
        pages = {1006-1026},
          doi = {10.1086/511812},
archivePrefix = {arXiv},
       eprint = {astro-ph/0612017},
 primaryClass = {astro-ph},
       adsurl = {https://ui.adsabs.harvard.edu/abs/2007ApJ...658.1006M}
}

@ARTICLE{Bouquin2018,
       author = {{Bouquin}, Alexandre Y.~K. and {Gil de Paz}, Armando and {Mu{\~n}oz-Mateos}, Juan Carlos and {Boissier}, Samuel and {Sheth}, Kartik and {Zaritsky}, Dennis and {Peletier}, Reynier F. and {Knapen}, Johan H. and {Gallego}, Jes{\'u}s},
        title = "{The GALEX/S$^{4}$G Surface Brightness and Color Profiles Catalog. I. Surface Photometry and Color Gradients of Galaxies}",
      journal = {\apjs},
         year = 2018,
        month = feb,
       volume = {234},
       number = {2},
          eid = {18},
        pages = {18},
          doi = {10.3847/1538-4365/aaa384},
archivePrefix = {arXiv},
       eprint = {1710.00955},
 primaryClass = {astro-ph.GA},
       adsurl = {https://ui.adsabs.harvard.edu/abs/2018ApJS..234...18B}
}

@ARTICLE{Bigiel2010,
       author = {{Bigiel}, F. and {Leroy}, A. and {Walter}, F. and {Blitz}, L. and {Brinks}, E. and {de Blok}, W.~J.~G. and {Madore}, B.},
        title = "{Extremely Inefficient Star Formation in the Outer Disks of Nearby Galaxies}",
      journal = {\aj},
         year = 2010,
        month = nov,
       volume = {140},
       number = {5},
        pages = {1194-1213},
          doi = {10.1088/0004-6256/140/5/1194},
archivePrefix = {arXiv},
       eprint = {1007.3498},
 primaryClass = {astro-ph.CO},
       adsurl = {https://ui.adsabs.harvard.edu/abs/2010AJ....140.1194B}
}

@ARTICLE{profiler2016,
       author = {{Ciambur}, Bogdan C.},
        title = "{Profiler - A Fast and Versatile New Program for Decomposing Galaxy Light Profiles}",
      journal = {\pasa},
         year = 2016,
        month = dec,
       volume = {33},
          eid = {e062},
        pages = {e062},
          doi = {10.1017/pasa.2016.60},
archivePrefix = {arXiv},
       eprint = {1607.08620},
 primaryClass = {astro-ph.IM},
       adsurl = {https://ui.adsabs.harvard.edu/abs/2016PASA...33...62C}
}

@ARTICLE{Jades_dr1,
       author = {{Rieke}, Marcia J. and {Robertson}, Brant and {Tacchella}, Sandro and {Hainline}, Kevin and {Johnson}, Benjamin D. and {Hausen}, Ryan and {Ji}, Zhiyuan and {Willmer}, Christopher N.~A. and {Eisenstein}, Daniel J. and {Pusk{\'a}s}, D{\'a}vid and {Alberts}, Stacey and {Arribas}, Santiago and {Baker}, William M. and {Baum}, Stefi and {Bhatawdekar}, Rachana and {Bonaventura}, Nina and {Boyett}, Kristan and {Bunker}, Andrew J. and {Cameron}, Alex J. and {Carniani}, Stefano and {Charlot}, Stephane and {Chevallard}, Jacopo and {Chen}, Zuyi and {Curti}, Mirko and {Curtis-Lake}, Emma and {Danhaive}, A. Lola and {DeCoursey}, Christa and {Dressler}, Alan and {Egami}, Eiichi and {Endsley}, Ryan and {Helton}, Jakob M. and {Hviding}, Raphael E. and {Kumari}, Nimisha and {Looser}, Tobias J. and {Lyu}, Jianwei and {Maiolino}, Roberto and {Maseda}, Michael V. and {Nelson}, Erica J. and {Rieke}, George and {Rix}, Hans-Walter and {Sandles}, Lester and {Saxena}, Aayush and {Sharpe}, Katherine and {Shivaei}, Irene and {Skarbinski}, Maya and {Smit}, Renske and {Stark}, Daniel P. and {Stone}, Meredith and {Suess}, Katherine A. and {Sun}, Fengwu and {Topping}, Michael and {{\"U}bler}, Hannah and {Villanueva}, Natalia C. and {Wallace}, Imaan E.~B. and {Williams}, Christina C. and {Willott}, Chris and {Whitler}, Lily and {Witstok}, Joris and {Woodrum}, Charity},
        title = "{JADES Initial Data Release for the Hubble Ultra Deep Field: Revealing the Faint Infrared Sky with Deep JWST NIRCam Imaging}",
      journal = {\apjs},
         year = 2023,
        month = nov,
       volume = {269},
       number = {1},
          eid = {16},
        pages = {16},
          doi = {10.3847/1538-4365/acf44d},
archivePrefix = {arXiv},
       eprint = {2306.02466},
 primaryClass = {astro-ph.GA},
       adsurl = {https://ui.adsabs.harvard.edu/abs/2023ApJS..269...16R}
}

@ARTICLE{2016Momcheva_3dhst,
       author = {{Momcheva}, Ivelina G. and {Brammer}, Gabriel B. and {van Dokkum}, Pieter G. and {Skelton}, Rosalind E. and {Whitaker}, Katherine E. and {Nelson}, Erica J. and {Fumagalli}, Mattia and {Maseda}, Michael V. and {Leja}, Joel and {Franx}, Marijn and {Rix}, Hans-Walter and {Bezanson}, Rachel and {Da Cunha}, Elisabete and {Dickey}, Claire and {F{\"o}rster Schreiber}, Natascha M. and {Illingworth}, Garth and {Kriek}, Mariska and {Labb{\'e}}, Ivo and {Ulf Lange}, Johannes and {Lundgren}, Britt F. and {Magee}, Daniel and {Marchesini}, Danilo and {Oesch}, Pascal and {Pacifici}, Camilla and {Patel}, Shannon G. and {Price}, Sedona and {Tal}, Tomer and {Wake}, David A. and {van der Wel}, Arjen and {Wuyts}, Stijn},
        title = "{The 3D-HST Survey: Hubble Space Telescope WFC3/G141 Grism Spectra, Redshifts, and Emission Line Measurements for \raisebox{-0.5ex}\textasciitilde 100,000 Galaxies}",
      journal = {\apjs},
         year = 2016,
        month = aug,
       volume = {225},
       number = {2},
          eid = {27},
        pages = {27},
          doi = {10.3847/0067-0049/225/2/27},
archivePrefix = {arXiv},
       eprint = {1510.02106},
 primaryClass = {astro-ph.GA},
       adsurl = {https://ui.adsabs.harvard.edu/abs/2016ApJS..225...27M}
}

@ARTICLE{Hogg_Kcorr,
       author = {{Hogg}, David W. and {Baldry}, Ivan K. and {Blanton}, Michael R. and {Eisenstein}, Daniel J.},
        title = "{The K correction}",
      journal = {arXiv e-prints},
         year = 2002,
        month = oct,
          eid = {astro-ph/0210394},
        pages = {astro-ph/0210394},
          doi = {10.48550/arXiv.astro-ph/0210394},
archivePrefix = {arXiv},
       eprint = {astro-ph/0210394},
 primaryClass = {astro-ph},
       adsurl = {https://ui.adsabs.harvard.edu/abs/2002astro.ph.10394H}
}

@ARTICLE{Suchira2024,
       author = {{Sarkar}, Suchira and {Saha}, Kanak},
        title = "{Finding massive double-exponential disk galaxies with extended low surface brightness stellar disk -- an IllustrisTNG exploration}",
      journal = {arXiv e-prints},
         year = 2024,
        month = sep,
          eid = {arXiv:2409.20309},
        pages = {arXiv:2409.20309},
          doi = {10.48550/arXiv.2409.20309},
archivePrefix = {arXiv},
       eprint = {2409.20309},
 primaryClass = {astro-ph.GA},
       adsurl = {https://ui.adsabs.harvard.edu/abs/2024arXiv240920309S}
}

@ARTICLE{Gil_de_paz_2005,
       author = {{Gil de Paz}, A. and {Madore}, B.~F. and {Boissier}, S. and {Swaters}, R. and {Popescu}, C.~C. and {Tuffs}, R.~J. and {Sheth}, K. and {Kennicutt}, Jr., R.~C. and {Bianchi}, L. and {Thilker}, D. and {Martin}, D.~C.},
        title = "{Discovery of an Extended Ultraviolet Disk in the Nearby Galaxy NGC 4625}",
      journal = {\apjl},
         year = 2005,
        month = jul,
       volume = {627},
       number = {1},
        pages = {L29-L32},
          doi = {10.1086/432054},
archivePrefix = {arXiv},
       eprint = {astro-ph/0506357},
 primaryClass = {astro-ph},
       adsurl = {https://ui.adsabs.harvard.edu/abs/2005ApJ...627L..29G}
}

@ARTICLE{kanak_saha_AUDFCat,
       author = {{Saha}, Kanak and {Maulick}, Soumil and {Pandey}, Pushpak and {Bhattacharya}, Souradeep and {Borgohain}, Anshuman and {Mondal}, Chayan and {Rafelski}, Marc and {Kataria}, Manish and {Teplitz}, Harry I. and {Tandon}, Shyam N. and {Windhorst}, Rogier A. and {Elmegreen}, Bruce G. and {Herenz}, Edmund Christian and {Rutkowski}, Michael},
        title = "{The AstroSat UV Deep Field South. I. Far- and Near-ultraviolet Source Catalog of the GOODS South Region}",
      journal = {\apjs},
         year = 2024,
        month = dec,
       volume = {275},
       number = {2},
          eid = {28},
        pages = {28},
          doi = {10.3847/1538-4365/ad7e2a},
archivePrefix = {arXiv},
       eprint = {2408.03629},
 primaryClass = {astro-ph.GA},
       adsurl = {https://ui.adsabs.harvard.edu/abs/2024ApJS..275...28S}
}

@ARTICLE{Minima_stat,
       author = {{Pandey}, Pushpak and {Saha}, Kanak},
        title = "{A Geometric Approach to Estimate Background in Astronomical Images}",
      journal = {\apjs},
         year = 2025,
        month = feb,
       volume = {276},
       number = {2},
          eid = {52},
        pages = {52},
          doi = {10.3847/1538-4365/ad9906},
archivePrefix = {arXiv},
       eprint = {2411.17566},
 primaryClass = {astro-ph.IM},
       adsurl = {https://ui.adsabs.harvard.edu/abs/2025ApJS..276...52P}
}

@ARTICLE{Moffett2012,
       author = {{Moffett}, Amanda J. and {Kannappan}, Sheila J. and {Baker}, Andrew J. and {Laine}, Seppo},
        title = "{Extended Ultraviolet Disks and Ultraviolet-bright Disks in Low-mass E/S0 Galaxies}",
      journal = {\apj},
         year = 2012,
        month = jan,
       volume = {745},
       number = {1},
          eid = {34},
        pages = {34},
          doi = {10.1088/0004-637X/745/1/34},
archivePrefix = {arXiv},
       eprint = {1111.0959},
 primaryClass = {astro-ph.CO},
       adsurl = {https://ui.adsabs.harvard.edu/abs/2012ApJ...745...34M}
}

@ARTICLE{Lemoinas2011,
       author = {{Lemonias}, Jenna J. and {Schiminovich}, David and {Thilker}, David and {Wyder}, Ted K. and {Martin}, D. Christopher and {Seibert}, Mark and {Treyer}, Marie A. and {Bianchi}, Luciana and {Heckman}, Timothy M. and {Madore}, Barry F. and {Rich}, R. Michael},
        title = "{The Space Density of Extended Ultraviolet (XUV) Disks in the Local Universe and Implications for Gas Accretion onto Galaxies}",
      journal = {\apj},
         year = 2011,
        month = jun,
       volume = {733},
       number = {2},
          eid = {74},
        pages = {74},
          doi = {10.1088/0004-637X/733/2/74},
archivePrefix = {arXiv},
       eprint = {1104.4501},
 primaryClass = {astro-ph.CO},
       adsurl = {https://ui.adsabs.harvard.edu/abs/2011ApJ...733...74L}
}

@ARTICLE{Whittaker_2019ApJS..244...16W,
       author = {{Whitaker}, Katherine E. and {Ashas}, Mohammad and {Illingworth}, Garth and {Magee}, Daniel and {Leja}, Joel and {Oesch}, Pascal and {van Dokkum}, Pieter and {Mowla}, Lamiya and {Bouwens}, Rychard and {Franx}, Marijn and {Holden}, Bradford and {Labb{\'e}}, Ivo and {Rafelski}, Marc and {Teplitz}, Harry and {Gonzalez}, Valentino},
        title = "{The Hubble Legacy Field GOODS-S Photometric Catalog}",
      journal = {\apjs},
         year = 2019,
        month = sep,
       volume = {244},
       number = {1},
          eid = {16},
        pages = {16},
          doi = {10.3847/1538-4365/ab3853},
archivePrefix = {arXiv},
       eprint = {1908.05682},
 primaryClass = {astro-ph.GA},
       adsurl = {https://ui.adsabs.harvard.edu/abs/2019ApJS..244...16W}
}

@ARTICLE{Spectrum_VLT_2010A&A...512A..12B,
       author = {{Balestra}, I. and {Mainieri}, V. and {Popesso}, P. and {Dickinson}, M. and {Nonino}, M. and {Rosati}, P. and {Teimoorinia}, H. and {Vanzella}, E. and {Cristiani}, S. and {Cesarsky}, C. and {Fosbury}, R.~A.~E. and {Kuntschner}, H. and {Rettura}, A.},
        title = "{The Great Observatories Origins Deep Survey. VLT/VIMOS spectroscopy in the GOODS-south field: Part II}",
      journal = {\aap},
         year = 2010,
        month = mar,
       volume = {512},
          eid = {A12},
        pages = {A12},
          doi = {10.1051/0004-6361/200913626},
archivePrefix = {arXiv},
       eprint = {1001.1115},
 primaryClass = {astro-ph.CO},
       adsurl = {https://ui.adsabs.harvard.edu/abs/2010A&A...512A..12B}
}

@software{Photutils_2022zndo....596036B,
       author = {{Bradley}, Larry and {Sip{\H{o}}cz}, Brigitta and {Robitaille}, Thomas and {Tollerud}, Erik and {Vin{\'\i}cius}, Z{\'e} and {Deil}, Christoph and {Barbary}, Kyle and {Wilson}, Tom J and {Busko}, Ivo and {Donath}, Axel and {G{\"u}nther}, Hans Moritz and {Cara}, Mihai and {Lim}, P.~L. and {Me{\ss}linger}, Sebastian and {Burnett}, Zach and {Conseil}, Simon and {Droettboom}, Michael and {Bostroem}, Azalee and {Bray}, E.~M. and {Andersen Bratholm}, Lars and {Jamieson}, William and {Ginsburg}, Adam and {Barentsen}, Geert and {Craig}, Matt and {Pascual}, Sergio and {Rathi}, Shivangee and {Perrin}, Marshall and {Morris}, Brett M. and {Perren}, Gabriel},
        title = "{astropy/photutils: 1.12.0}",
         year = 2024,
        month = apr,
          eid = {10.5281/zenodo.596036},
          doi = {10.5281/zenodo.596036},
      version = {1.12.0},
    publisher = {Zenodo},
       adsurl = {https://ui.adsabs.harvard.edu/abs/2022zndo....596036B}
}

@ARTICLE{Astropy_2022ApJ...935..167A,
       author = {{Astropy Collaboration} and {Price-Whelan}, Adrian M. and {Lim}, Pey Lian and {Earl}, Nicholas and {Starkman}, Nathaniel and {Bradley}, Larry and {Shupe}, David L. and {Patil}, Aarya A. and {Corrales}, Lia and {Brasseur}, C.~E. and {N{\"o}the}, Maximilian and {Donath}, Axel and {Tollerud}, Erik and {Morris}, Brett M. and {Ginsburg}, Adam and {Vaher}, Eero and {Weaver}, Benjamin A. and {Tocknell}, James and {Jamieson}, William and {van Kerkwijk}, Marten H. and {Robitaille}, Thomas P. and {Merry}, Bruce and {Bachetti}, Matteo and {G{\"u}nther}, H. Moritz and {Aldcroft}, Thomas L. and {Alvarado-Montes}, Jaime A. and {Archibald}, Anne M. and {B{\'o}di}, Attila and {Bapat}, Shreyas and {Barentsen}, Geert and {Baz{\'a}n}, Juanjo and {Biswas}, Manish and {Boquien}, M{\'e}d{\'e}ric and {Burke}, D.~J. and {Cara}, Daria and {Cara}, Mihai and {Conroy}, Kyle E. and {Conseil}, Simon and {Craig}, Matthew W. and {Cross}, Robert M. and {Cruz}, Kelle L. and {D'Eugenio}, Francesco and {Dencheva}, Nadia and {Devillepoix}, Hadrien A.~R. and {Dietrich}, J{\"o}rg P. and {Eigenbrot}, Arthur Davis and {Erben}, Thomas and {Ferreira}, Leonardo and {Foreman-Mackey}, Daniel and {Fox}, Ryan and {Freij}, Nabil and {Garg}, Suyog and {Geda}, Robel and {Glattly}, Lauren and {Gondhalekar}, Yash and {Gordon}, Karl D. and {Grant}, David and {Greenfield}, Perry and {Groener}, Austen M. and {Guest}, Steve and {Gurovich}, Sebastian and {Handberg}, Rasmus and {Hart}, Akeem and {Hatfield-Dodds}, Zac and {Homeier}, Derek and {Hosseinzadeh}, Griffin and {Jenness}, Tim and {Jones}, Craig K. and {Joseph}, Prajwel and {Kalmbach}, J. Bryce and {Karamehmetoglu}, Emir and {Ka{\l}uszy{\'n}ski}, Miko{\l}aj and {Kelley}, Michael S.~P. and {Kern}, Nicholas and {Kerzendorf}, Wolfgang E. and {Koch}, Eric W. and {Kulumani}, Shankar and {Lee}, Antony and {Ly}, Chun and {Ma}, Zhiyuan and {MacBride}, Conor and {Maljaars}, Jakob M. and {Muna}, Demitri and {Murphy}, N.~A. and {Norman}, Henrik and {O'Steen}, Richard and {Oman}, Kyle A. and {Pacifici}, Camilla and {Pascual}, Sergio and {Pascual-Granado}, J. and {Patil}, Rohit R. and {Perren}, Gabriel I. and {Pickering}, Timothy E. and {Rastogi}, Tanuj and {Roulston}, Benjamin R. and {Ryan}, Daniel F. and {Rykoff}, Eli S. and {Sabater}, Jose and {Sakurikar}, Parikshit and {Salgado}, Jes{\'u}s and {Sanghi}, Aniket and {Saunders}, Nicholas and {Savchenko}, Volodymyr and {Schwardt}, Ludwig and {Seifert-Eckert}, Michael and {Shih}, Albert Y. and {Jain}, Anany Shrey and {Shukla}, Gyanendra and {Sick}, Jonathan and {Simpson}, Chris and {Singanamalla}, Sudheesh and {Singer}, Leo P. and {Singhal}, Jaladh and {Sinha}, Manodeep and {Sip{\H{o}}cz}, Brigitta M. and {Spitler}, Lee R. and {Stansby}, David and {Streicher}, Ole and {{\v{S}}umak}, Jani and {Swinbank}, John D. and {Taranu}, Dan S. and {Tewary}, Nikita and {Tremblay}, Grant R. and {de Val-Borro}, Miguel and {Van Kooten}, Samuel J. and {Vasovi{\'c}}, Zlatan and {Verma}, Shresth and {de Miranda Cardoso}, Jos{\'e} Vin{\'\i}cius and {Williams}, Peter K.~G. and {Wilson}, Tom J. and {Winkel}, Benjamin and {Wood-Vasey}, W.~M. and {Xue}, Rui and {Yoachim}, Peter and {Zhang}, Chen and {Zonca}, Andrea and {Astropy Project Contributors}},
        title = "{The Astropy Project: Sustaining and Growing a Community-oriented Open-source Project and the Latest Major Release (v5.0) of the Core Package}",
      journal = {\apj},
         year = 2022,
        month = aug,
       volume = {935},
       number = {2},
          eid = {167},
        pages = {167},
          doi = {10.3847/1538-4357/ac7c74},
archivePrefix = {arXiv},
       eprint = {2206.14220},
 primaryClass = {astro-ph.IM},
       adsurl = {https://ui.adsabs.harvard.edu/abs/2022ApJ...935..167A}
}

@ARTICLE{2020SciPy-NMeth,
  author  = {Virtanen, Pauli and Gommers, Ralf and Oliphant, Travis E. and
            Haberland, Matt and Reddy, Tyler and Cournapeau, David and
            Burovski, Evgeni and Peterson, Pearu and Weckesser, Warren and
            Bright, Jonathan and {van der Walt}, St{\'e}fan J. and
            Brett, Matthew and Wilson, Joshua and Millman, K. Jarrod and
            Mayorov, Nikolay and Nelson, Andrew R. J. and Jones, Eric and
            Kern, Robert and Larson, Eric and Carey, C J and
            Polat, {\.I}lhan and Feng, Yu and Moore, Eric W. and
            {VanderPlas}, Jake and Laxalde, Denis and Perktold, Josef and
            Cimrman, Robert and Henriksen, Ian and Quintero, E. A. and
            Harris, Charles R. and Archibald, Anne M. and
            Ribeiro, Ant{\^o}nio H. and Pedregosa, Fabian and
            {van Mulbregt}, Paul and {SciPy 1.0 Contributors}},
  title   = {{{SciPy} 1.0: Fundamental Algorithms for Scientific
            Computing in Python}},
  journal = {Nature Methods},
  year    = {2020},
  volume  = {17},
  pages   = {261--272},
  adsurl  = {https://rdcu.be/b08Wh},
  doi     = {10.1038/s41592-019-0686-2},
}

@ARTICLE{Thilker_2007ApJS..173..538T,
       author = {{Thilker}, David A. and {Bianchi}, Luciana and {Meurer}, Gerhardt and {Gil de Paz}, Armando and {Boissier}, Samuel and {Madore}, Barry F. and {Boselli}, Alessandro and {Ferguson}, Annette M.~N. and {Mu{\~n}oz-Mateos}, Juan Carlos and {Madsen}, Greg J. and {Hameed}, Salman and {Overzier}, Roderik A. and {Forster}, Karl and {Friedman}, Peter G. and {Martin}, D. Christopher and {Morrissey}, Patrick and {Neff}, Susan G. and {Schiminovich}, David and {Seibert}, Mark and {Small}, Todd and {Wyder}, Ted K. and {Donas}, Jos{\'e} and {Heckman}, Timothy M. and {Lee}, Young-Wook and {Milliard}, Bruno and {Rich}, R. Michael and {Szalay}, Alex S. and {Welsh}, Barry Y. and {Yi}, Sukyoung K.},
        title = "{A Search for Extended Ultraviolet Disk (XUV-Disk) Galaxies in the Local Universe}",
      journal = {\apjs},
         year = 2007,
        month = dec,
       volume = {173},
       number = {2},
        pages = {538-571},
          doi = {10.1086/523853},
archivePrefix = {arXiv},
       eprint = {0712.3555},
 primaryClass = {astro-ph},
       adsurl = {https://ui.adsabs.harvard.edu/abs/2007ApJS..173..538T}
}

@ARTICLE{Thilker_2005ApJ...619L..79T,
       author = {{Thilker}, David A. and {Bianchi}, Luciana and {Boissier}, Samuel and {Gil de Paz}, Armando and {Madore}, Barry F. and {Martin}, D. Christopher and {Meurer}, Gerhardt R. and {Neff}, Susan G. and {Rich}, R. Michael and {Schiminovich}, David and {Seibert}, Mark and {Wyder}, Ted K. and {Barlow}, Tom A. and {Byun}, Yong-Ik and {Donas}, Jose and {Forster}, Karl and {Friedman}, Peter G. and {Heckman}, Timothy M. and {Jelinsky}, Patrick N. and {Lee}, Young-Wook and {Malina}, Roger F. and {Milliard}, Bruno and {Morrissey}, Patrick and {Siegmund}, Oswald H.~W. and {Small}, Todd and {Szalay}, Alex S. and {Welsh}, Barry Y.},
        title = "{Recent Star Formation in the Extreme Outer Disk of M83}",
      journal = {\apjl},
         year = 2005,
        month = jan,
       volume = {619},
       number = {1},
        pages = {L79-L82},
          doi = {10.1086/425251},
archivePrefix = {arXiv},
       eprint = {astro-ph/0411306},
 primaryClass = {astro-ph},
       adsurl = {https://ui.adsabs.harvard.edu/abs/2005ApJ...619L..79T}
}

@ARTICLE{2021ApJPadave,
       author = {{Padave}, Mansi and {Borthakur}, Sanchayeeta and {Gim}, Hansung B. and {Jansen}, Rolf A. and {Thilker}, David and {Heckman}, Timothy and {Kennicutt}, Robert C. and {Momjian}, Emmanuel and {Fox}, Andrew J.},
        title = "{DIISC-II: Unveiling the Connections between Star Formation and Interstellar Medium in the Extended Ultraviolet Disk of NGC 3344}",
      journal = {\apj},
         year = 2021,
        month = dec,
       volume = {923},
       number = {2},
          eid = {199},
        pages = {199},
          doi = {10.3847/1538-4357/ac2c01},
archivePrefix = {arXiv},
       eprint = {2110.07590},
 primaryClass = {astro-ph.GA},
       adsurl = {https://ui.adsabs.harvard.edu/abs/2021ApJ...923..199P}
}

@ARTICLE{2022NaturBorgohain,
       author = {{Borgohain}, Anshuman and {Saha}, Kanak and {Elmegreen}, Bruce and {Gogoi}, Rupjyoti and {Combes}, Francoise and {Tandon}, Shyam N.},
        title = "{Extended far-ultraviolet emission in distant dwarf galaxies}",
      journal = {\nat},
         year = 2022,
        month = jul,
       volume = {607},
       number = {7919},
        pages = {459-462},
          doi = {10.1038/s41586-022-04905-9},
archivePrefix = {arXiv},
       eprint = {2207.10708},
 primaryClass = {astro-ph.GA},
       adsurl = {https://ui.adsabs.harvard.edu/abs/2022Natur.607..459B}
}
\bibliographystyle{aasjournal}

\appendix

\section{The Forward Modelling of galactic Disks}
\label{Appendix:Forward modelling}
To identify the XUV properties of these galaxies, we use the JWST F356W observations to mark the $80\%$ luminosity radius in rest-frame Ks wavelengths. The narrow PSF FWHM of JWST F356W ($\sim 0.1 \arcsec$) can identify features in these galaxies at a sub-kpc resolution at this redshift range. Hence, we directly use the observations to infer the $K_{80}$ radius.

To infer the properties of the rest frame FUV-intrinsic disk of these galaxies, we use UVIT N242W band, which has a PSF FWHM of $1.2\arcsec$, providing a resolution of $\sim 6.5 $kpc. Hence 
We use a forward modelling approach to model the intrinsic disk.
We assume the light profile of the FUV emission would be dominated by a single exponential disk, with less bulge contribution; hence, we use a single exponential profile to estimate the length scales and XUV emission between the $K_{80}$ and the $R_{SFR}$ limit derived from the intrinsic disk model.

\begin{figure*}[ht!]
\centering
\includegraphics[width=1\textwidth]{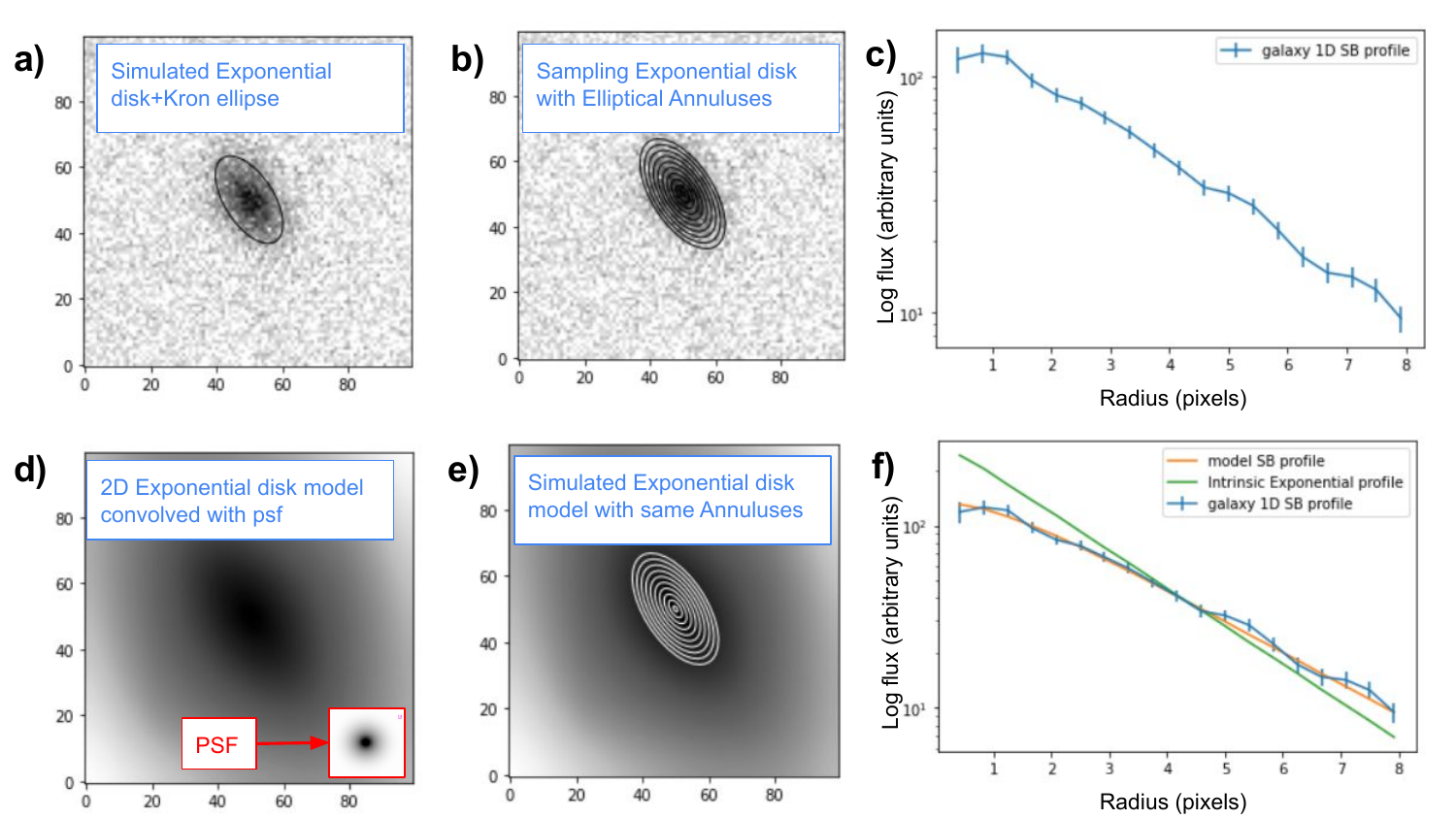}
\caption{
Forward-modeling procedure used to recover intrinsic surface brightness (SB) profiles.
\textbf{(a)} Simulated observation of a disk galaxy with an intrinsic exponential light profile.
\textbf{(b)} Annular bins used to sample the SB distribution.
\textbf{(c)} Observed SB profile extracted using the annuli in panel (b).
\textbf{(d)} Two-dimensional exponential disk model convolved with the observational PSF.
\textbf{(e)} PSF-convolved model sampled with the same annuli to generate a model 1D SB profile.
\textbf{(f)} Best-fit modeled 1D SB profile compared with the intrinsic (unconvolved) exponential profile of the simulated galaxy.
}
\label{fig:forward_modelling_1}
\end{figure*}

To model the intrinsic disk of a galaxy, we first estimate its ellipticity and position angle via isophotal fitting and Kron ellipse estimation using SExtractor (Figure \ref{fig:forward_modelling_1}a). Then we put elliptical annuli (Figure \ref{fig:forward_modelling_1}b) to estimate the Surface brightness profile of the disk galaxy (Figure \ref{fig:forward_modelling_1}c). Next we generate a 2D exponential disk using the same ellipticity and position angle, convolve it with our model PSF (equation \ref{eqn:exponential_profile}:Figure \ref{fig:forward_modelling_1}d), and use the same annuli to extract the surface brightness model (Figure \ref{fig:forward_modelling_1}e), which is then fitted to the surface brightness profile of the galaxy (Figure \ref{fig:forward_modelling_1}f) using a least square fitting algorithm `Curvefit' from \cite{2020SciPy-NMeth}.

\begin{equation}
    I(R)=\int_{R'} I_0\exp(-R/R_s)*PSF(R'-R)dR'
    \label{eqn:exponential_profile}
\end{equation}

\begin{figure*}[ht!]
\centering
\includegraphics[width=1\textwidth]{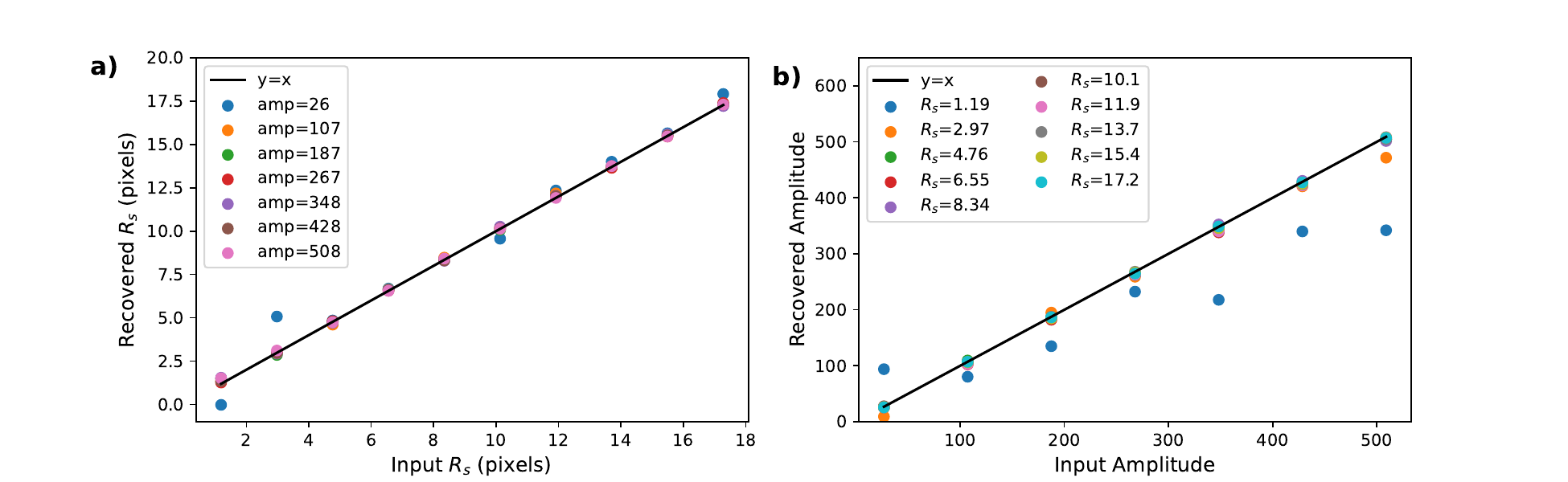}
\caption{Recovery of intrinsic disk scalengths and amplitude from the forward modelling process}
\label{fig:forward_modelling_2}
\end{figure*}

To test whether the above algorithm is accurately able to recover the intrinsic disc properties, which are $I_0$ (amplitude), and $R_s$ (disc scalelength) in equation \ref{eqn:exponential_profile}. We simulate a series of images with exponential disks, convolved with the N242W PSF, with their Amplitudes ranging from 26 counts per pixel to 508 counts per pixel. And for each amplitude, we use about 10 length scales ranging from 1.2 pixels to 17.2 pixels. We make these images with Poisson noise properties similar to the N242W image. We compare the recovered Amplitude and Length scales using the above algorithm in Figure \ref{fig:forward_modelling_2}. We note that in Figure \ref{fig:forward_modelling_2} a, we recover the length scales pretty efficiently, except for the cases with amp=26 counts and input $R_s<3 $ pix. Also in \ref{fig:forward_modelling_2} b, we see that for almost all cases of $R_s=1.19$ pix, we don't see a reliable Amplitude recovery, this length scale also corresponds to Kron radius $\approx$ 4 pix . 

From this test, we conclude that for length scales $\lesssim$ PSF FWHM, irrespective of the brightness of the UV disk, we do not have a reliable recovery of disk amplitude, and for low brightness disks, also, we may not be reliably recovering the disk scalelengths, which may affect our measurements of intrinsic $R_{SFR}$ radius of the galaxy. Thus, we put a cutoff of disk sizes at $2''$ kron radius ($\approx$4.7 pix) to avoid the unreliable disk fitting in our sample.

\section{The Errors on Fitting via MCMC}
\label{Appendix:MCMC}
\begin{figure*}
\centering
\includegraphics[width=1\textwidth]{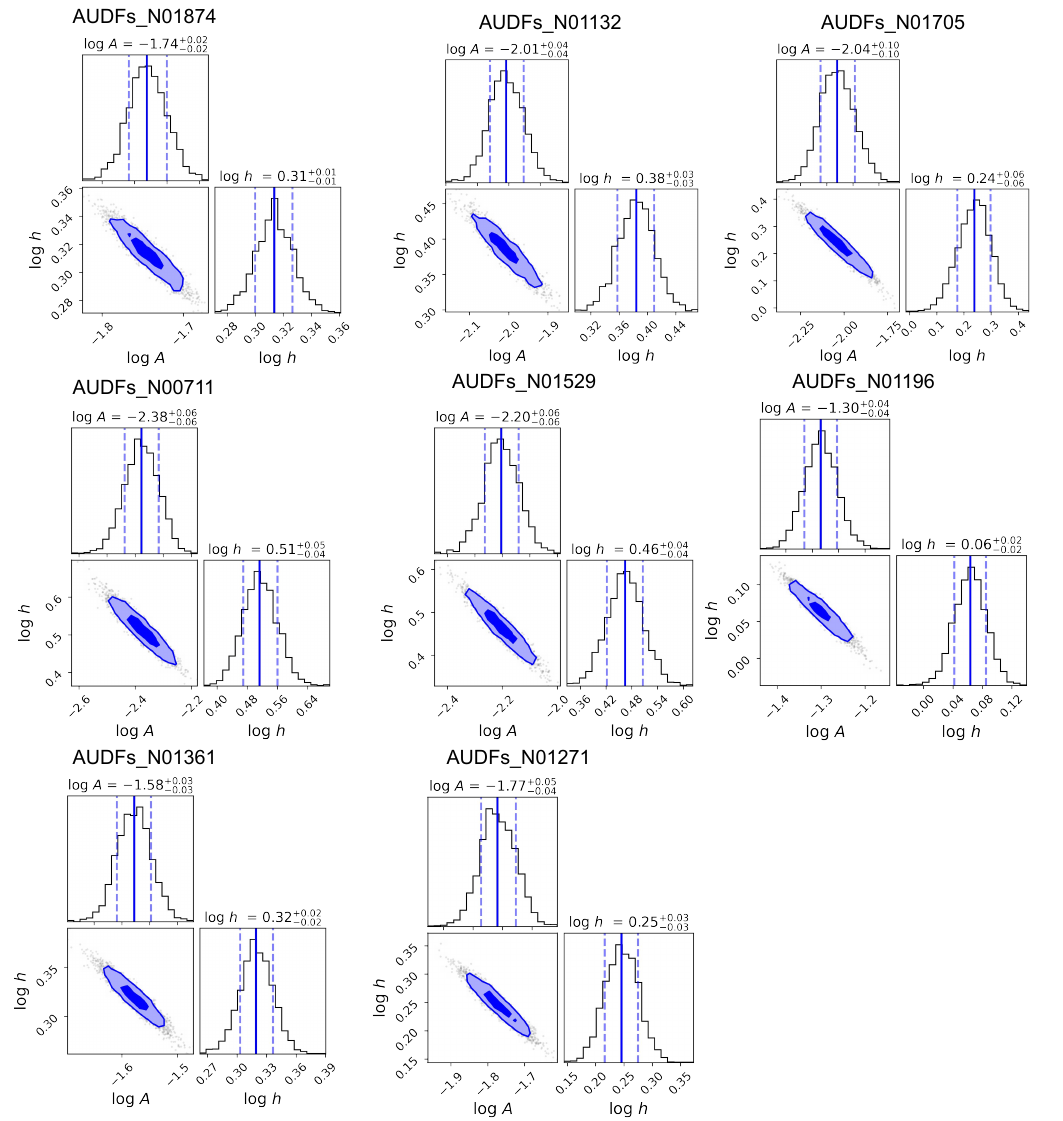}
\caption{Corner-plots depicting the fitting parameters of exponential disks of the XUV candidates, where log A represents the log Amplitude of the exponential disk ($I_0$) in cps per pixel and log h represents the log of exponential length scale ($R_s$) in pixels for the N242W band. The blue contours in the scatter plot represents the 1$\sigma$ and 2$\sigma$ levels  }
\label{fig:Type_II_emcee}
\end{figure*}

To robustly estimate uncertainties in the surface brightness fitting and derived LSB disk properties (e.g., $S_{\rm LSB}/S_{K80}$), we employ the \texttt{emcee} Markov Chain Monte Carlo (MCMC) sampler. The fitting is performed in logarithmic space for the normalization $A$ and scale length $h$ (corresponding to $I_0$ and $R_s$ in Equation~\ref{eqn:exponential_profile}). We use 16 walkers evolved for 2000 iterations. The median (50th percentile) of the posterior distributions of $\log A$ and $\log h$ is adopted as the best-fit value, while the 16th and 84th percentiles define the 68\% ($1\sigma$) confidence intervals (shown as solid and dashed blue lines, respectively, in Figure~\ref{fig:Type_II_emcee}). These parameter uncertainties are propagated to derive errors on the LSB disk area ($S_{\rm LSB}$) and the modeled FUV surface brightness of the LSB region.
 
\section{Cosmological correction}
\label{appendix:cosmological_corr}

Following the cosmological dimming calculation discussed in 
\citet{Pandey_Saha_Borthakur}, the observed monochromatic 
surface brightness decreases as $(1+z)^{-3}$, corresponding 
to a dimming of
\begin{equation}
    \Delta\mu_{\nu}=7.5\log_{10}(1+z),
\end{equation}
which amounts to $\sim1.2$-$1.6$ mag~arcsec$^{-2}$ 
over the redshift range $z=0.45$-$0.65$. In nearby XUV 
galaxies, the UV-bright LSB regions typically exhibit 
surface brightnesses of $\sim26$-$27.3$ 
mag~arcsec$^{-2}$ \citep{Thilker_2007ApJS..173..538T,2021ApJPadave,2025Bernaud}. 
Assuming comparable intrinsic surface brightnesses, these 
regions would appear at $\sim27.2$-$28.9$ 
mag~arcsec$^{-2}$ at the redshifts considered here, 
before accounting for bandpass-dependent K-corrections 
and other observational effects.

Individual UV-bright complexes in nearby XUV galaxies 
also provide a reference for the luminosities of the 
star-forming regions associated with Type I XUV features. 
For instance, \citet{Gil_de_paz_2005} 
reported FUV luminosities of 
$10^{23.0}$-$10^{24.5}$ erg~s$^{-1}$~Hz$^{-1}$ 
for individual complexes in the XUV disk of NGC 4625, 
while \citet{Dong_2008} reported UV 
photometry and stellar population properties for 136 
UV-bright clumps in the outer disk of M83. At the 
redshifts of our sample, however, such individual 
complexes would not be spatially resolved, given the 
considerably coarser physical resolution of our UVIT 
observations. The Type I features detected in our sample 
may therefore comprise spatially blended associations 
of star-forming complexes, whose integrated UV emission 
contributes to their detectability despite cosmological 
dimming.

To assess the sensitivity of our N242W observations 
to extended UV emission, we estimate the $3\sigma$ 
surface-brightness limit from background fluctuations 
within concentric annuli. For an annulus centred at 
radius $r$ and having width $\Delta r$, the mean flux 
per unit area is given by
\begin{equation}
    \tilde{f}(r)=
    \frac{\sum_{i,j\in\mathrm{annulus}}f_{i,j}}
    {A_{\mathrm{annulus}}},
\end{equation}
where $f_{i,j}$ is the flux in the $(i,j)$-th pixel 
and $A_{\mathrm{annulus}}$ is the annular area in 
arcsec$^2$, given by
\begin{equation}
    A_{\mathrm{annulus}}=
    \pi\left[
    \left(r+\frac{\Delta r}{2}\right)^2-
    \left(r-\frac{\Delta r}{2}\right)^2
    \right].
\end{equation}
Assuming independent pixel-to-pixel background 
fluctuations with a uniform rms 
$\sigma_{\mathrm{pix}}$, the uncertainty in the 
mean flux per unit area is
\begin{equation}
    \tilde{\sigma}_{\mathrm{annulus}}=
    \frac{\sigma_{\mathrm{pix}}}
    {\sqrt{N_{\mathrm{pix}}}\,p^2},
\end{equation}
where $N_{\mathrm{pix}}$ is the number of pixels 
within the annulus and $p$ is the pixel scale in 
arcsec~pixel$^{-1}$. The corresponding $3\sigma$ 
surface-brightness limit is
\begin{equation}
    \mu_{\mathrm{limit}}=
    ZP-2.5\log_{10}
    \left(3\tilde{\sigma}_{\mathrm{annulus}}\right),
\end{equation}
where $ZP$ is the photometric zero point for flux 
expressed in the same units as 
$\tilde{\sigma}_{\mathrm{annulus}}$.

We adopt an annular width of $0.42''$, corresponding 
to the UVIT pixel scale, and estimate the limits at 
$r=2''$ and $4''$, corresponding to the minimum 
Kron radius adopted for sample selection and the 
typical radius of our galaxies, respectively. Using 
the background rms values reported in 
\citet{kanak_saha_AUDFCat}, we obtain $3\sigma$ 
surface-brightness limits of $\sim28.1$ and 
$28.5$ mag~arcsec$^{-2}$ for the shallow and deep 
regions, respectively, at $r=2''$. At $r=4''$, 
these limits are $\sim28.5$ and 
$29.0$ mag~arcsec$^{-2}$, respectively. These 
limits are comparable to, or fainter than, the 
expected surface brightnesses of XUV LSB regions 
at the redshifts considered here, suggesting that 
our N242W observations are sufficiently deep to 
detect extended UV emission associated with Type II 
XUV features, subject to the spatial extent and 
observational characteristics of the structures.

\end{document}